\pdfoutput=1
\documentclass[aps,prb,twocolumn,10pt,superscriptaddress,longbibliography,floatfix]{revtex4-2}

\usepackage[T1]{fontenc}
\usepackage{amsmath,amssymb,amsfonts,mathtools}
\usepackage{booktabs}
\usepackage{graphicx}
\usepackage{tikz}
\usetikzlibrary{shapes,arrows}
\usepackage[colorlinks=true,linkcolor=blue!60!black,citecolor=blue!60!black,urlcolor=blue!60!black]{hyperref}

\newcommand{\Tr}{\operatorname{Tr}}
\newcommand{\tr}{\operatorname{tr}}

\begin{document}

\title{Chiral three-state Potts topological order in a honeycomb qutrit model}

\author{Kazem Bitaghsir Fadafan}
\email{bitaghsir@shahroodut.ac.ir}
\affiliation{Faculty of Physics, Shahrood University of Technology, P.O.~Box 3619995161, Shahrood, Iran}

\author{Wei Cui}
\email{cwei@bimsa.cn}
\affiliation{Beijing Institute of Mathematical Sciences and Applications (BIMSA), Huaibei Town, Huairou District, Beijing 101408, China}

\author{Babak Haghighat}
\email{babakhaghighat@tsinghua.edu.cn}
\affiliation{Beijing Institute of Mathematical Sciences and Applications (BIMSA), Huaibei Town, Huairou District, Beijing 101408, China}
\affiliation{Yau Mathematical Sciences Center, Tsinghua University, Beijing 100084, China}

\author{Shailesh Lal}
\email{shailesh.hri@gmail.com}
\affiliation{Beijing Institute of Mathematical Sciences and Applications (BIMSA), Huaibei Town, Huairou District, Beijing 101408, China}

\begin{abstract}
We construct a local qutrit Hamiltonian on a honeycomb torus by coupling critical three-state Potts chains along neighboring rows. The interchain interaction preserves exact plaquette fluxes and is designed to produce a gapped bulk and chiral boundary by pairing chiral/anti-chiral parafermionic modes. Exact flux conservation enables finite-size diagonalization, complemented on larger tori by coherent tensor-network variational states and energy-based neural-network controls. In the physical qutrit basis, the bulk modular commutator is consistent with the chiral central charge $c_-=4/5$. Minimum-entanglement bases on three noncontractible winding cuts recover the modular $S$-matrices and relative twist phase of Fibonacci and Abelian $\mathbb{Z}_3$ topological order. At flux-pinning strength $U=10$, we deterministically certify a physical gap above the six lowest states on $4\times4$ ($\Delta_{\mathrm{phys}}\simeq2.172$), $6\times4$, $4\times6$, and $4\times8$ tori---with variational neutral spacings of $2.05$--$2.60$ on $4\times6$ and $4\times8$---and prove a volume-independent energy cost of at least $2.789$ per flux defect. Together, these spectral and entanglement results provide finite-volume evidence for $\mathrm{Fib}\boxtimes\overline{\mathrm{SU}(3)_1}$ chiral Potts topological order in a microscopic spin model.
\end{abstract}

\maketitle

\section{Introduction}
\label{sec:intro}

Chiral topological phases in two spatial dimensions combine a gapped bulk with gapless boundary modes whose energy transport has a preferred handedness. Whereas the Ising topological order~\cite{Kitaev2006} is realized by free Majorana fermions, the chiral three-state Potts phase is an interacting generalization hosting parafermions and non-Abelian Fibonacci anyons $\varepsilon$ obeying $\varepsilon\times\varepsilon=\mathbf{1}\oplus\varepsilon$. Because Fibonacci braiding is computationally universal, microscopic realizations of such phases remain an active goal in condensed-matter physics and quantum information~\cite{mong2014fibonacci,mong,Stoudenmire2015}.

Coupled-wire and coupled-chain constructions~\cite{TeoKane2014,mong2014fibonacci,mong,Stoudenmire2015} offer a natural theoretical route: an array of critical three-state Potts chains supplies counterpropagating chiral parafermion fields $\psi_{R,y}$ and $\psi_{L,y}$ ($c_R=c_L=4/5$), and pairing $\psi_{R,y}$ with $\psi_{L,y+1}$ via a relevant interchain perturbation ($\Delta=4/3$) opens a bulk gap on its massive branch while leaving unpaired $c_-=4/5$ chiral edges. Turning this continuum picture into a local two-dimensional spin Hamiltonian with one qutrit per lattice vertex, however, poses two sharp challenges. First, individual lattice parafermions carry nonlocal disorder strings and are dominated in the infrared by a more relevant staggered field $\Phi_{R/L}$ of scaling dimension $\Delta_\Phi=7/15<\Delta_\psi=2/3$~\cite{mong}. Second, moving beyond classical defect partition functions~\cite{FadafanCuiHaghighatLal2026} or formal conformal blocks to genuine bulk wavefunctions requires working directly in a local physical spin Hilbert space where spatial partial traces capture phase-sensitive quantum entanglement.

In this work we construct and analyze a local three-state clock (qutrit) Hamiltonian on the brick-wall honeycomb torus motivated by coupled critical Potts chains~\cite{mong2014fibonacci,mong} and the conserved-flux bond algebra of generalized Kitaev clock models~\cite{bjtq}. Our key microscopic ingredient is a flux-preserving four-endpoint interchain filter that suppresses the competing staggered parafermion sector at cubic order in momentum around $k=\pi$. We clarify how our phased brick-wall bond algebra differs algebraically and spectrally from the published model of Ref.~\cite{bjtq}, compare symmetric and unequal endpoint weights across all exact-diagonalization (ED) geometries, and evaluate two complementary entanglement diagnostics strictly in the physical qutrit basis: the bulk modular commutator $J(A,B,C)$ targeting $4\pi/15$~\cite{KSAA2022chiral}, and minimum-entanglement states (MESs) on three primitive winding cuts probing the modular $S$ matrix and relative twist phase of $\mathrm{Fib}\boxtimes\overline{\mathrm{SU}(3)_1}$~\cite{mes,ZhangGroverVishwanath2015}. Throughout, we separate the exact microscopic $\mathbb{Z}_3$ center multiplicity on even-by-even tori from the dynamical neutral doublet, develop a flux-compressed, two-stage overlap method to evaluate physical-basis modular commutators on interacting disks of up to $24$ qutrits without forming $\rho_{ABC}$, and combine entanglement measurements with deterministic finite-volume spectral enclosures and volume-independent flux-defect lower bounds.

The paper is organized as follows. Section~\ref{sec:coupled-chains} summarizes the critical Potts chain, lattice parafermions, and the staggered-field obstruction. Section~\ref{sec:model} introduces the honeycomb qutrit Hamiltonian, its conserved plaquette fluxes, the four-endpoint bridge, and its comparison with Ref.~\cite{bjtq}. Section~\ref{sec:diagnostics} describes our flat-flux wavefunctions, variational representations, entanglement diagnostics, and spectral-bound framework. Section~\ref{sec:results} presents the numerical and certified spectral and entanglement results, and Sec.~\ref{sec:conclusions} concludes. Appendix~\ref{app:modular-data} collects the chiral Potts modular data entering our comparisons, and Appendix~\ref{app:methods} documents the exact lattice region masks, the large-disk modular-commutator algorithm, and the deterministic spectral-bound constructions.

\section{Coupled critical Potts chains and staggered-mode suppression}
\label{sec:coupled-chains}

Consider a ferromagnetic three-state Potts chain of $L$ qutrits ($\mathcal H_j\simeq\mathbb C^3$) with local clock and shift operators $Z_j|n_j\rangle=\omega^{n_j}|n_j\rangle$, $X_j|n_j\rangle=|n_j+1\bmod 3\rangle$, and $p_j=Z_jX_j$ ($\omega=e^{2\pi i/3}$), obeying the Weyl algebra
\begin{equation}
 X_j^3=Z_j^3=p_j^3=I,\quad
 Z_jX_j=\omega X_jZ_j,\quad
 p_jX_j=\omega X_jp_j,
 \label{eq:weyl}
\end{equation}
and commuting on distinct sites. The open-chain Hamiltonian
\begin{equation}
 H_{\mathrm{Potts}}
 =-J\sum_{j=1}^{L-1}(Z_j^\dagger Z_{j+1}+\mathrm{h.c.})
 -f\sum_{j=1}^{L}(X_j+X_j^\dagger)
 \label{eq:potts-chain}
\end{equation}
commutes with the global $\mathbb Z_3$ generator $Q=\prod_{j=1}^L X_j$. At the ferromagnetic self-dual point $J=f>0$, the infrared (IR) theory is the critical three-state Potts conformal field theory (CFT) with $c_R=c_L=4/5$~\cite{zf,cardycft}.

Using left- and right-extending disorder strings $S_{R,j}=\prod_{k<j}X_k$ and $S_{L,j}=\prod_{k>j}X_k$, the Fradkin--Kadanoff transformation defines two reflection-related families of lattice parafermions~\cite{Fendley:2012vv,mong}:
\begin{equation}
 \begin{aligned}
  \alpha_{R,2j-1}&=S_{R,j}Z_j,& \alpha_{R,2j}&=\omega S_{R,j}Z_jX_j,\\
  \alpha_{L,2j-1}&=S_{L,j}Z_j,& \alpha_{L,2j}&=\omega S_{L,j}Z_jX_j.
 \end{aligned}
 \label{eq:fk-endpoints}
\end{equation}
Writing $\alpha_m\equiv\alpha_{R,m}$ ($m=1,\ldots,2L$), they obey $\alpha_m^3=I$ and $\alpha_m^r\alpha_n^s=\omega^{rs}\alpha_n^s\alpha_m^r$ for $m<n$. Because the disorder strings cancel in adjacent products, $X_j=\omega^2\alpha_{2j-1}^\dagger\alpha_{2j}$ and $Z_j^\dagger Z_{j+1}=\omega^2\alpha_{2j}^\dagger\alpha_{2j+1}$, the critical chain ($J=f$) takes the uniform interacting bilinear form $H_{\mathrm{Potts}}^{\mathrm{crit}}=-J\sum_{m=1}^{2L-1}(\omega^2\alpha_m^\dagger\alpha_{m+1}+\mathrm{h.c.})$, on which Kramers--Wannier duality acts as the half-site shift $\alpha_m\mapsto\alpha_{m+1}$.

In the scaling limit with lattice spacing $\ell$, each lattice parafermion expands in continuum fields of compatible symmetry and twist~\cite{mong},
\begin{equation}
 \begin{aligned}
  \alpha_{R,m}&\sim A_R\ell^{2/3}\psi_R(x_m)+(-1)^m B_R\ell^{7/15}\Phi_R(x_m)+\cdots,\\
  \alpha_{L,m}&\sim A_L\ell^{2/3}\psi_L(x_m)+(-1)^m B_L\ell^{7/15}\Phi_L(x_m)+\cdots.
 \end{aligned}
 \label{eq:continuum-exp}
\end{equation}
Here $\psi_R$ and $\psi_L$ are the desired chiral parafermions with conformal weights $(0,2/3)$ and $(2/3,0)$ ($\Delta_\psi=2/3$), whereas $\Phi_R\sim[\varepsilon,\sigma]$ and $\Phi_L\sim[\sigma,\varepsilon]$ are nonchiral staggered primaries with scaling dimension $\Delta_\Phi=\frac25+\frac1{15}=\frac7{15}$ (Appendix~\ref{app:modular-data}). Because $\Delta_\Phi<\Delta_\psi$, a single lattice parafermion is dominated at long distances by $\Phi_{R/L}$.

\begin{figure}[tbp]
\centering
\definecolor{pfBlue}{HTML}{26558A}
\definecolor{pfPlum}{HTML}{8C405B}
\definecolor{pfTeal}{HTML}{086F70}
\definecolor{pfPanel}{HTML}{F0F4F3}
\begin{tikzpicture}[x=0.86cm,y=1.08cm,every node/.style={font=\footnotesize}]
 \fill[pfPanel,rounded corners=4pt] (0.50,0.22) rectangle (6.45,1.82);
 \node[anchor=west,font=\scriptsize\bfseries,text=pfTeal,align=left] at (6.58,1.02) {gapped\\bulk};
 \foreach \y/\lab in {0/1,1/2,2/3}{
  \draw[gray!45,line width=0.65pt] (0,\y)--(6.95,\y);
  \node[anchor=east,font=\scriptsize] at (-0.10,\y) {row $\lab$};
  \draw[pfBlue,line width=1.25pt,->] (0.70,\y+0.13)--(2.25,\y+0.13);
  \draw[pfPlum,line width=1.25pt,->] (6.25,\y-0.13)--(4.70,\y-0.13);
 }
 \foreach \y in {0,1}{
  \draw[pfTeal,line width=1.15pt,dashed] (2.25,\y+0.13)--(4.70,\y+0.87);
  \fill[pfTeal] (2.25,\y+0.13) circle (1.4pt) (4.70,\y+0.87) circle (1.4pt);
 }
 \node[pfBlue,above=1.5pt,font=\scriptsize] at (1.35,0.13) {$\psi_{R,1}$};
 \node[pfBlue,above=1.5pt,font=\scriptsize] at (1.35,1.13) {$\psi_{R,2}$};
 \node[pfBlue,above=1.5pt,font=\scriptsize] at (1.85,2.13) {$\psi_{R,3}$ ($R$ edge)};
 \node[pfPlum,below=1.5pt,font=\scriptsize] at (5.25,-0.13) {$\psi_{L,1}$ ($L$ edge)};
 \node[pfPlum,below=1.5pt,font=\scriptsize] at (5.65,0.87) {$\psi_{L,2}$};
 \node[pfPlum,below=1.5pt,font=\scriptsize] at (5.65,1.87) {$\psi_{L,3}$};
 \node[pfTeal,font=\tiny,fill=pfPanel,inner sep=1.2pt] at (3.48,0.50) {$-g\,\psi_{R,1}^\dagger\psi_{L,2}+\mathrm{h.c.}$};
 \node[pfTeal,font=\tiny,fill=pfPanel,inner sep=1.2pt] at (3.48,1.50) {$-g\,\psi_{R,2}^\dagger\psi_{L,3}+\mathrm{h.c.}$};
\end{tikzpicture}
\caption{Coupled-chain construction of a chiral three-state Potts phase. Right-moving parafermions $\psi_{R,y}$ (blue) on row $y$ pair with left-moving parafermions $\psi_{L,y+1}$ (plum) on row $y+1$ via Eq.~\eqref{eq:continuum-interchain} (teal dashed links). On the massive branch ($g>0$), interior pairs gap out (shaded bulk), leaving unpaired chiral $c=4/5$ edge modes $\psi_{L,1}$ and $\psi_{R,L_y}$.}
\label{fig:coupled-rows}
\end{figure}
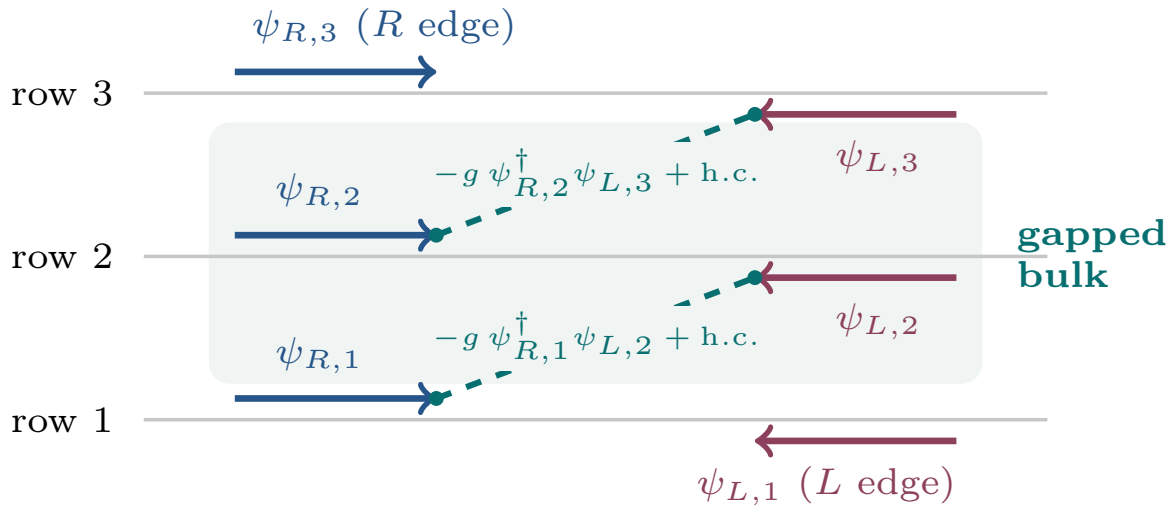

To build a chiral 2D bulk phase from $L_y$ parallel critical rows ($H_0=\sum_{y=1}^{L_y} H_{\mathrm{Potts},y}^{\mathrm{crit}}$), we target the oriented continuum interchain perturbation~\cite{mong2014fibonacci}
\begin{equation}
 H_{\mathrm{int}}^{\mathrm{CFT}}
 =-g\sum_{y=1}^{L_y-1}\int dx\,\bigl[\psi_{R,y}^\dagger(x)\psi_{L,y+1}(x)+\mathrm{h.c.}\bigr],
 \label{eq:continuum-interchain}
\end{equation}
illustrated in Fig.~\ref{fig:coupled-rows}. Its scaling dimension is $\Delta_{\mathrm{int}}=4/3<2$, so the dimensionless coupling grows under renormalization as $d\widetilde g/d\log b=(2/3)\widetilde g+O(\widetilde g^2)$. On the massive branch ($g>0$ in the appropriate phase convention), the paired counterpropagating sectors on rows $(y,y+1)$ open a bulk gap with two degenerate vacua per pair, while the negative-coupling branch flows to the gapless tricritical Ising CFT ($c=7/10$)~\cite{mong2014fibonacci}. On an open strip, all interior modes pair up, leaving unpaired chiral $c=4/5$ parafermion edges $\psi_{L,1}$ and $\psi_{R,L_y}$ ($c_-=4/5$).

Crucially, naive interchain bilinears of single lattice parafermions generate $\Phi_R^\dagger\Phi_L$ ($\Delta=14/15$) and $\psi_R^\dagger\Phi_L,\Phi_R^\dagger\psi_L$ ($\Delta=17/15$), all strictly more relevant than $\psi_R^\dagger\psi_L$ ($\Delta=4/3$). Summing adjacent endpoints cancels the leading staggered term,
\begin{equation}
 \begin{aligned}
  \alpha_{R/L,2j-1}+\alpha_{R/L,2j}
  &=S_{R/L,j}Z_j(I+\omega X_j)\\
  &\sim 2A_{R/L}\ell^{2/3}\psi_{R/L}(x_j),
 \end{aligned}
 \label{eq:chiral-probes}
\end{equation}
yet the resulting bilinear still carries nonlocal disorder strings. Next we realize this filtered coupling locally on a honeycomb qutrit lattice with exact conserved plaquette fluxes.

\section{Honeycomb qutrit Hamiltonian}
\label{sec:model}

\subsection{Brick-wall lattice, critical rows, and conserved fluxes}
\label{subsec:lattice-flux}

\begin{figure}[htbp]
\centering
\definecolor{pottsField}{HTML}{086F70}
\definecolor{pottsChain}{HTML}{26558A}
\definecolor{pottsBridge}{HTML}{8C405B}
\definecolor{pottsFlux}{HTML}{976019}
\definecolor{pottsFaceFill}{HTML}{F8EED8}

\begin{tikzpicture}[
    x=1.50cm,y=1.40cm,
    every node/.style={
        font=\fontsize{9}{11}\selectfont,
        inner sep=1pt
    },
    bond/.style={
        line width=1.65pt,
        line cap=round
    },
    continuation/.style={
        densely dashed,
        line width=0.85pt
    },
    odd/.style={
        circle,
        fill=pottsChain,
        minimum size=4.6pt,
        inner sep=0pt
    },
    even/.style={
        diamond,
        draw=pottsField,
        fill=white,
        line width=0.8pt,
        minimum size=6.1pt,
        inner sep=0pt
    }]

\coordinate (A) at (1,0);
\coordinate (B) at (2,0);
\coordinate (C) at (3,0);
\coordinate (D) at (3,1);
\coordinate (E) at (2,1);
\coordinate (G) at (1,1);

\fill[pottsFaceFill]
    (A)--(B)--(C)--(D)--(E)--(G)--cycle;

\draw[bond,pottsField]
    (0,0)--(A)
    (B)--(C)
    (G)--(E)
    (D)--(4,1)
    (2,2)--(3,2);

\draw[bond,pottsChain]
    (A)--(B)
    (C)--(4,0)
    (E)--(D)
    (3,2)--(4,2);

\draw[bond,pottsBridge]
    (A)--(G)
    (C)--(D)
    (E)--(2,2)
    (4,1)--(4,2);

\draw[continuation,pottsChain!65]
    (0,0)--(-0.33,0)
    (G)--(0.67,1)
    (2,2)--(1.67,2)
    (4,1)--(4.33,1);

\draw[continuation,pottsField!65]
    (4,0)--(4.33,0)
    (4,2)--(4.33,2);

\draw[continuation,pottsBridge!65]
    (B)--(2,-0.13)
    (4,0)--(4,-0.23)
    (3,2)--(3,2.23);

\foreach \pt in {(0,0),(B),(4,0),(G),(D),(2,2),(4,2)}
    \node[odd] at \pt {};

\foreach \pt in {(A),(C),(E),(4,1),(3,2)}
    \node[even] at \pt {};

\node[anchor=east] at (-0.40,0) {row $y$};
\node[anchor=east] at (0.60,1) {row $y+1$};
\node[anchor=east] at (1.60,2) {row $y+2$};

\node[below=6pt] at (A) {$A\,(X^{-1})$};
\node[below=6pt] at (B) {$B\,(p^\dagger)$};
\node[below=6pt] at (C) {$C\,(Z)$};

\node[above=5pt] at (D) {$D\,(X^{-1})$};

\node[anchor=south east,xshift=-4pt,yshift=5pt]
    at (E) {$E\,(p^\dagger)$};

\node[above=5pt,xshift=-5pt]
    at (G) {$G\,(Z)$};

\node[text=pottsFlux,font=\small]
    at (2,0.52) {$F_{i,y}$};

\node[text=pottsField,above=2pt]
    at (0.5,0) {$t_{i,y}$};

\node[text=pottsChain,above=2pt]
    at (1.5,0) {$d_{i,y}$};

\node[text=pottsBridge,left=3pt]
    at (1,0.5) {$v_{i,y}$};

\node[text=pottsBridge,right=3pt]
    at (3,0.5) {$v_{i+1,y}$};

\end{tikzpicture}

\caption{Brick-wall representation of the honeycomb qutrit lattice. Teal, blue, and plum bonds represent $t_{i,y}$, $d_{i,y}$, and $v_{i,y}$ of Eq.~\eqref{eq:clock-bonds}. The shaded hexagon carries the conserved plaquette flux $F_{i,y}$ of Eq.~\eqref{eq:face-flux}, whose local Weyl factors are marked at vertices $A,B,C,D,E,G$ (with overall phase $\omega$).}
\label{fig:brickwall}
\end{figure}
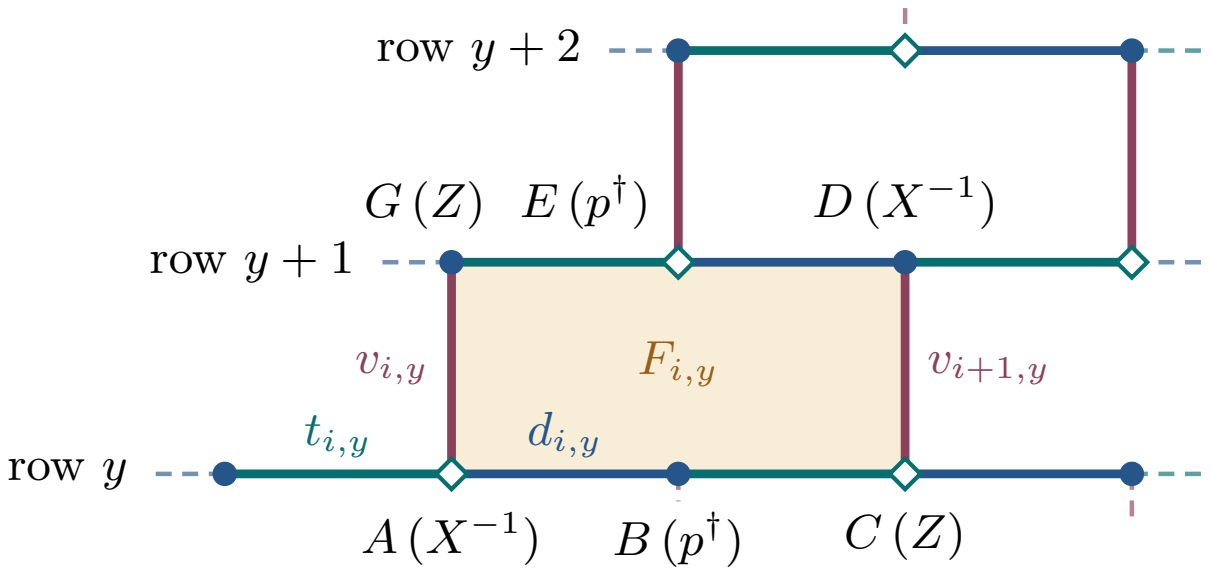

We consider a periodic brick-wall honeycomb torus of $M=L_xL_y$ unit cells $(i,y)$ modulo $(L_x,L_y)$, with two physical qutrits ($a=o,e$) per cell and full Hilbert space
\begin{equation}
 \mathcal H_{\mathrm{phys}}
 =\bigotimes_{y=1}^{L_y}\bigotimes_{i=1}^{L_x}
 (\mathcal H_{o,i,y}\otimes\mathcal H_{e,i,y}),
 \qquad
 \dim\mathcal H_{\mathrm{phys}}=3^{2M}.
\end{equation}
With $p_{a,i,y}=Z_{a,i,y}X_{a,i,y}$, define three elementary bond operators (Fig.~\ref{fig:brickwall}):
\begin{equation}
 \begin{aligned}
  t_{i,y}&=X_{o,i,y}X_{e,i,y},&
  d_{i,y}&=Z_{e,i,y}^\dagger Z_{o,i+1,y},\\
  v_{i,y}&=p_{e,i,y}^\dagger p_{o,i,y+1}.
 \end{aligned}
 \label{eq:clock-bonds}
\end{equation}
Each bond is unitary with $t_{i,y}^3=d_{i,y}^3=v_{i,y}^3=I$, and bonds of the same type commute. Pairs of different types commute unless they share a vertex, where
\begin{equation}
 \begin{aligned}
  t_{i,y}d_{i,y}&=\omega d_{i,y}t_{i,y}, &
  t_{i+1,y}d_{i,y}&=\omega^{-1}d_{i,y}t_{i+1,y},\\
  t_{i,y}v_{i,y}&=\omega v_{i,y}t_{i,y}, &
  t_{i,y+1}v_{i,y}&=\omega^{-1}v_{i,y}t_{i,y+1},\\
  d_{i,y}v_{i,y}&=\omega v_{i,y}d_{i,y}, &
  d_{i-1,y+1}v_{i,y}&=\omega v_{i,y}d_{i-1,y+1}.
 \end{aligned}
 \label{eq:bond-algebra}
\end{equation}

When interchain coupling is absent, each row 
\begin{equation}
    H_y=-h\sum_{i=1}^{L_x}(t_{i,y}+d_{i,y}+\mathrm{h.c.})
\end{equation}
conserves the intra-cell relative clock operator $R_{i,y}=Z_{o,i,y}^\dagger Z_{e,i,y}$ with eigenvalues $\omega^{r_i}$ ($r_i\in\mathbb Z_3$). Identifying $|m,m+r_i\rangle\leftrightarrow|m\rangle$ yields one effective qutrit per cell with $t_{i,y}=X_{i,y}$ and $d_{i,y}=\omega^{-r_i}Z_{i,y}^\dagger Z_{i+1,y}$. Absorbing the local phases via $\widetilde Z_{i,y}=\omega^{-\sum_{j<i}r_j}Z_{i,y}$ reduces $H_y$ to the standard critical three-state Potts chain with $\mathbb Z_3$ boundary twist $\Omega_y=\prod_{i=1}^{L_x}R_{i,y}^\dagger=\prod_{i=1}^{L_x}d_{i,y}$.

Every hexagonal plaquette carries an exact conserved flux operator (Fig.~\ref{fig:brickwall}),
\begin{equation}
 \begin{aligned}
  F_{i,y}
  &=\omega\, v_{i+1,y}^\dagger t_{i+1,y}^\dagger d_{i,y}^\dagger
    v_{i,y} d_{i,y+1} t_{i,y+1}^\dagger\\
  &=\omega\, X_A^\dagger p_B^\dagger Z_C X_D^\dagger p_E^\dagger Z_G,
 \end{aligned}
 \label{eq:face-flux}
\end{equation}
which obeys $F_{i,y}^3=I$, $[F_{i,y},F_{j,y'}]=0$, and commutes with every elementary bond $t,d,v$, hence with any Hamiltonian built from them. On a periodic torus, the product of all fluxes equals the global $\mathbb Z_3$ symmetry $\prod_{i,y}F_{i,y}=\prod_{i,y}t_{i,y}=\prod_r X_r$. Searching for a linear relation $\prod_{i,y}F_{i,y}^{n_{i,y}}=I$ over $\mathbb F_3$ forces $n_{i+1,y}=-n_{i,y}$ and $n_{i,y+1}=-n_{i,y}\pmod 3$, which admits a nontrivial solution---the checkerboard identity
\begin{equation}
 \prod_{i,y}F_{i,y}^{(-1)^{i+y}}=I
 \label{eq:checkerboard}
\end{equation}
---if and only if both $L_x$ and $L_y$ are even. Setting $\delta=1$ when both periods are even and $\delta=0$ otherwise, there are $M-\delta$ independent face constraints, so the zero-flux (flat) subspace $F_{i,y}=I$ has exact dimension
\begin{equation}
 \dim\mathcal H_{\mathrm{flat}}=3^{2M-(M-\delta)}=3^{M+\delta}.
 \label{eq:flat-dim}
\end{equation}
On a $4\times4$ torus ($32$ physical qutrits), this reduces the Hilbert space from $3^{32}$ to $3^{17}$ without approximation.

To energetically select the flat sector, we introduce the local projector $\Pi_{i,y}=\frac13(I+F_{i,y}+F_{i,y}^\dagger)$ and add the flux-pinning penalty 
\begin{equation}
H_{\mathrm{flux}}=U\sum_{i,y}(I-\Pi_{i,y}),\quad U\ge0
\end{equation} which shifts any sector with $n_f$ nonflat plaquettes upward by $Un_f$ while leaving all flat-sector eigenvectors and energy differences strictly independent of $U$.

Finally, let $T_x$ and $T_y$ be the generator of translation symmetry along $x$ and $y$ direction of the lattice. The relations $[H(U),T_x]=[H(U),T_y]=[T_x,T_y]=0$ allows momentum projection onto $k_\mu=2\pi n_\mu/L_\mu$, reducing each irreducible bond-algebra block dimension by roughly $M=L_xL_y$. On $4\times4$, the zero-momentum sector of a single bond representation drops 
to $2\,691\,711$, enabling exact Lanczos diagonalization over all $16$ momenta.

\subsection{Four-endpoint interchain filter and Hamiltonian}
\label{subsec:four-endpoint}

\begin{figure*}[t]
\centering
\includegraphics[width=0.78\textwidth]{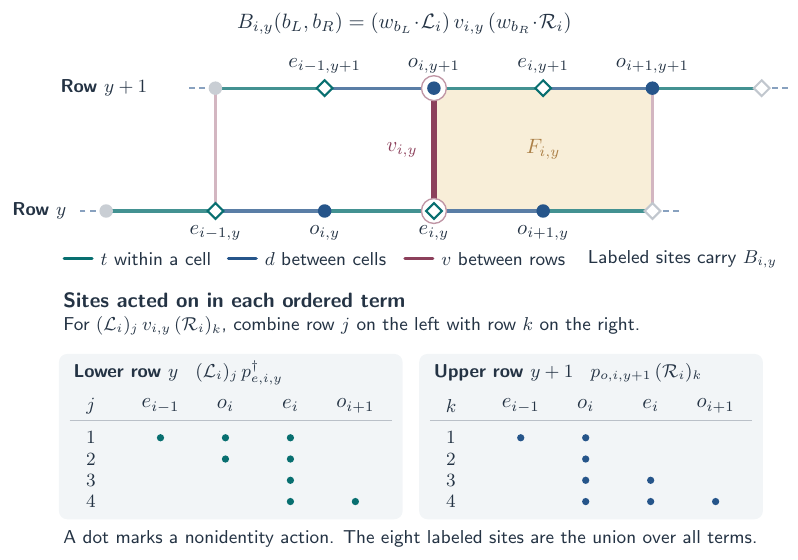}
\caption{Physical support of the four-endpoint interchain bridge $B_{i,y}(b_L,b_R)$ of Eq.~\eqref{eq:endpoint-words} on the brick-wall honeycomb lattice. The union over all $16$ ordered terms $(\mathcal L_i)_j v_{i,y}(\mathcal R_i)_k$ acts on the eight labeled qutrits spanning rows $y$ and $y+1$ while preserving every hexagonal flux $F_{j,y'}$.}
\label{fig:b-support}
\end{figure*}

Using the Fradkin--Kadanoff relations 
\begin{equation*}
    \alpha_{R,2j}=\omega\alpha_{R,2j-1}X_j,\quad \alpha_{L,2j}=\omega^2\alpha_{L,2j-1}X_j^\dagger,
\end{equation*} the two-endpoint bilinear of Eq.~\eqref{eq:chiral-probes} factorizes as $(I+\omega X_{j,y})\alpha_{R,2j,y}^\dagger\alpha_{L,2j-1,y+1}(I+\omega^2 X_{j,y+1}^\dagger)$. Identifying $\alpha_{R,2j,y}^\dagger\alpha_{L,2j-1,y+1}\leftrightarrow v_{j,y}$ and $X_{j,y}\leftrightarrow t_{j,y}$ yields the local two-endpoint bridge $$B^{(2)}_{j,y}=(I+\omega t_{j,y})v_{j,y}(I+\omega^2 t_{j,y+1}^\dagger)$$ acting on four physical qutrits.

As shown in Sec.~\ref{subsec:results-filter}, two endpoints alone leave strong staggered contamination at finite coupling. We therefore extend the filter to four consecutive half-site positions on each row. Defining $P_{i,y}=\omega^2 d_{i,y}t_{i+1,y}$, $Q_{i,y}=d_{i,y}t_{i,y}^\dagger$, and weight vector $w_b=(b,1-b,1-b,b)$, with unprimed (primed) bonds on row $y$ ($y+1$), the four-endpoint bridge is
\begin{equation} \label{eq:endpoint-words}
     B_{i,y}(b_L,b_R)=\bigl(w_{b_L}\cdot\mathcal L_i\bigr)\,v_{i,y}\,\bigl(w_{b_R}\cdot\mathcal R_i\bigr) 
\end{equation}
with left and right contributions given by 
\begin{equation}
 \begin{aligned}
  \mathcal L_i&=\bigl(P_{i-1},\;\omega t_i,\;I,\;\omega t_{i+1}P_i^\dagger\bigr),\\
  \mathcal R_i&=\bigl((Q'_{i-1})^\dagger\omega^2(t'_{i-1})^\dagger,\;I,\;\omega^2(t'_i)^\dagger,\;Q'_i\bigr)
 \end{aligned}
\end{equation}
At $b_L=b_R=0$, $B_{i,y}(0,0)=B^{(2)}_{i,y}$. In the half-site momentum space ($z=e^{ik}$), the bare filter polynomial factors as
\begin{equation}
 \begin{aligned}
  f_b(z)&=b+(1-b)z+(1-b)z^2+bz^3\\
        &=(1+z)\bigl[b+(1-2b)z+bz^2\bigr].
 \end{aligned}
 \label{eq:filter-poly}
\end{equation}
Every $b$ preserves the smooth chiral mode $f_b(1)=2$ and vanishes at the staggered momentum $f_b(-1)=0$. Whereas two endpoints give only a simple zero $f_0(z)=z(1+z)$, the symmetric four-endpoint weights $(1,3,3,1)/4$ give a cubic zero $f_{1/4}(z)=(1+z)^3/4$ that strongly suppresses the neighborhood of $k=\pi$. All $16$ ordered terms in Eq.~\eqref{eq:endpoint-words} act on the eight physical qutrits shown in Fig.~\ref{fig:b-support} and commute with every $F_{j,y'}$.

The full local, Hermitian, flux-conserving physical Hamiltonian is
\begin{equation}
 \begin{aligned}
  H(U)={}&-\sum_{i,y}\bigl[\zeta t_{i,y}+\zeta^{-1}d_{i,y}
          +gB_{i,y}(b_L,b_R)+\mathrm{h.c.}\bigr]\\
         &+U\sum_{i,y}(I-\Pi_{i,y}),
 \end{aligned}
 \label{eq:hamiltonian}
\end{equation}
where $\zeta$ tunes the intrarow field/bond ratio (reserving $\eta$ for the $\mathbb Z_3$ symmetry defect line in Appendix~\ref{app:modular-data}) and energies are measured in units of the $\zeta=1$ intrarow coupling. We study both the natural symmetric four-endpoint point
\begin{equation}
 (g,b_L,b_R,\zeta)_{\mathrm{sym}}=(0.85,1/4,1/4,1)
 \label{eq:sym-params}
\end{equation}
and the unequal-weight point
\begin{equation}
 (g,b_L,b_R,\zeta)=(0.85,0.24,0.32,0.98),
 \label{eq:uneq-params}
\end{equation}
selected from a twelve-point neighborhood of Eq.~\eqref{eq:sym-params} on the $5\times3$ strip (where all twelve points yield $J\in[0.718,0.796]$) and held fixed across all subsequent $4\times4$ through $7\times7$ energy optimizations and spectral certificates. Note that $f_b(-e^{iq})=-i(4b-1)q+O(q^2)$ still has small staggered slopes ($0.04$ and $0.28$, versus $1$ for two endpoints). Unless stated otherwise, larger-torus results use Eq.~\eqref{eq:uneq-params}, with direct symmetric comparisons in Sec.~\ref{sec:results}.

\subsection{Comparison with the generalized Kitaev clock model}
\label{subsec:bjtq-comparison}

Although motivated by the generalized $\mathbb Z_3$ Kitaev clock model of Barkeshli, Jiang, Thomale, and Qi (BJTQ)~\cite{bjtq}, Eq.~\eqref{eq:hamiltonian} is algebraically and physically inequivalent to published BJTQ, and no local unitary relates them:
(i) BJTQ assigns identical local Weyl orientations at every vertex, forcing $\prod_p W_p=I$ on all tori and hence flux rank $M-1$ and center multiplicity $3$ for every $(L_x,L_y)$ (rank $8$, multiplicity $3$ on $3\times3$), whereas our model satisfies Eq.~\eqref{eq:checkerboard} only on even-by-even tori, giving rank $M-\delta$ and multiplicity $3^\delta$ (rank $9$, multiplicity $1$ on $3\times3$).
(ii) Along a decoupled zigzag chain in BJTQ, each $x$-bond commutes with both adjacent $y$-bonds by the same phase $\omega$, whereas Eq.~\eqref{eq:bond-algebra} enforces opposite Potts phases $(\omega,\omega^{-1})$; even at $g=0$ on a flat $3\times3$ torus the ground energies differ ($-22.179123$ vs.\ $-23.053975$).
(iii) BJTQ uses unphased $(+1,+1)$ bridge weights rather than our Kramers--Wannier $(\omega,\omega^2)$ phasing and four-endpoint filter.
Exact flat-sector diagonalization on $3\times3$ at interchain couplings $0.10,0.45,0.60$ shows that published BJTQ has a single nondegenerate bond ground state below an excited pair ($E_1-E_0\in[0.977,1.163]$, $E_2-E_1\in[0.001,0.135]$; three low states total) and, in the matched $M_{a,a}=\omega$ orientation, a negative whole-cell modular commutator $J\in[-0.293,-0.228]$ characteristic of Abelian $\overline{\mathrm{SU}(3)_1}$ chirality. By contrast, Eq.~\eqref{eq:hamiltonian} isolates a neutral doublet with positive $J$ compatible with $\mathrm{Fib}\boxtimes\overline{\mathrm{SU}(3)_1}$.

\section{Microscopic wavefunctions and topological diagnostics}
\label{sec:diagnostics}

Before presenting our numerical results, we summarize how we represent low-energy torus wavefunctions (Sec.~\ref{subsec:wavefunctions}), how we certify finite-volume excitation gaps (Sec.~\ref{subsec:spectral-bounds}), and how we extract bulk chirality and modular data directly in the physical qutrit basis (Secs.~\ref{subsec:modular-j} and~\ref{subsec:winding-cuts}).

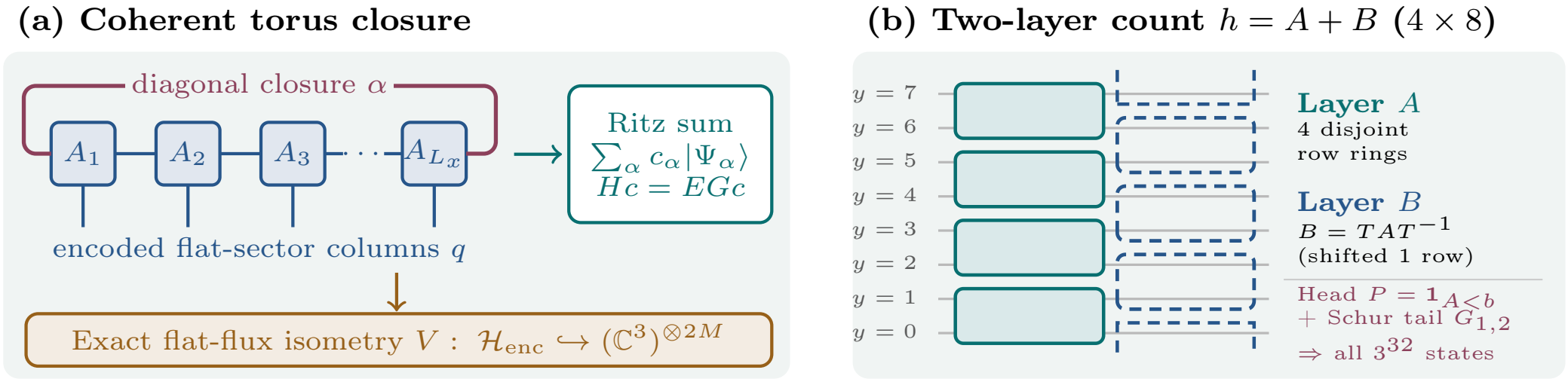
\begin{figure*}[t]
\centering
\definecolor{mTeal}{HTML}{086F70}
\definecolor{mBlue}{HTML}{26558A}
\definecolor{mPlum}{HTML}{8C405B}
\definecolor{mAmber}{HTML}{976019}
\definecolor{mPanel}{HTML}{F0F4F3}
\begin{tikzpicture}[every node/.style={font=\scriptsize}]
 \begin{scope}
  \node[anchor=west,font=\footnotesize\bfseries] at (-0.1,2.98) {(a) Coherent torus closure};
  \fill[mPanel,rounded corners=4pt] (-0.1,-0.15) rectangle (6.80,2.72);
  \foreach \x/\lab in {0.60/1,1.52/2,2.44/3,3.68/L_x}{
   \draw[mBlue,fill=mBlue!14,rounded corners=2pt,line width=0.8pt]
     (\x-0.28,1.55) rectangle (\x+0.28,2.10);
   \node[mBlue] at (\x,1.825) {$A_{\lab}$};
   \draw[mBlue,line width=0.8pt] (\x,1.55)--(\x,1.18);
  }
  \node[mBlue] at (3.06,1.825) {$\cdots$};
  \draw[mBlue,line width=0.8pt] (0.88,1.825)--(1.24,1.825)
    (1.80,1.825)--(2.16,1.825) (2.72,1.825)--(2.88,1.825) (3.24,1.825)--(3.40,1.825);
  \draw[mPlum,line width=1.0pt,rounded corners=3pt]
    (0.32,1.825)--(0.08,1.825)--(0.08,2.42)--(4.22,2.42)--(4.22,1.825)--(3.96,1.825);
  \node[mPlum,fill=mPanel,inner sep=1.5pt] at (2.15,2.42) {diagonal closure $\alpha$};
  \node[mBlue] at (2.15,0.98) {encoded flat-sector columns $q$};
  \draw[->,thick,mTeal] (4.38,1.82)--(4.80,1.82);
  \draw[mTeal,fill=white,rounded corners=3pt,line width=0.8pt]
    (4.86,1.22) rectangle (6.64,2.42);
  \node[align=center,text=mTeal] at (5.75,1.82) {Ritz sum\\$\sum_\alpha c_\alpha|\Psi_\alpha\rangle$\\$Hc=EGc$};
  \draw[->,thick,mAmber] (3.35,0.78)--(3.35,0.44);
  \draw[mAmber,fill=mAmber!12,rounded corners=3pt,line width=0.8pt]
    (0.10,-0.04) rectangle (6.64,0.42);
  \node[mAmber,font=\scriptsize] at (3.37,0.19) {Exact flat-flux isometry $V:\;\mathcal H_{\mathrm{enc}}\hookrightarrow(\mathbb C^3)^{\otimes 2M}$};
 \end{scope}

 \begin{scope}[shift={(7.45,0)}]
  \node[anchor=west,font=\footnotesize\bfseries] at (-0.1,2.98) {(b) Two-layer count $h=A+B$ ($4\times8$)};
  \fill[mPanel,rounded corners=4pt] (-0.1,-0.15) rectangle (6.15,2.72);
  \foreach \y in {0,...,7}{
   \draw[gray!55,line width=0.6pt] (0.65,{0.25+0.30*\y})--(3.55,{0.25+0.30*\y});
   \node[anchor=east,font=\tiny,gray!70!black] at (0.58,{0.25+0.30*\y}) {$y=\y$};
  }
  \foreach \y in {0,2,4,6}{
   \draw[mTeal,fill=mTeal!15,rounded corners=2pt,line width=0.85pt]
     (0.80,{0.16+0.30*\y}) rectangle (2.10,{0.64+0.30*\y});
  }
  \foreach \y in {1,3,5}{
   \draw[mBlue,densely dashed,line width=0.9pt,rounded corners=2pt]
     (2.22,{0.16+0.30*\y}) rectangle (3.42,{0.64+0.30*\y});
  }
  \draw[mBlue,densely dashed,line width=0.85pt] (2.22,2.26)--(3.42,2.26)--(3.42,2.56);
  \draw[mBlue,densely dashed,line width=0.85pt] (2.22,2.56)--(2.22,2.26);
  \draw[mBlue,densely dashed,line width=0.85pt] (2.22,0.08)--(2.22,0.34)--(3.42,0.34)--(3.42,0.08);
  \node[anchor=west,mTeal,font=\scriptsize\bfseries] at (3.68,2.25) {Layer $A$};
  \node[anchor=west,font=\tiny,align=left] at (3.68,1.92) {4 disjoint\\row rings};
  \node[anchor=west,mBlue,font=\scriptsize\bfseries] at (3.68,1.38) {Layer $B$};
  \node[anchor=west,font=\tiny,align=left] at (3.68,1.05) {$B=TAT^{-1}$\\(shifted 1 row)};
  \draw[gray!40] (3.68,0.72)--(5.95,0.72);
  \node[anchor=west,font=\tiny,align=left,text=mPlum] at (3.68,0.34) {Head $P=\mathbf{1}_{A<b}$\\+ Schur tail $G_{1,2}$\\$\Rightarrow$ all $3^{32}$ states};
 \end{scope}
\end{tikzpicture}
\caption{Larger-torus variational and spectral-certificate architectures. (a) Coherent sum of diagonal cylinder-MPS closures minimized via $Hc=EGc$, followed by exact isometric embedding $V$ into physical honeycomb qutrits. (b) Two-layer conditional-ring decomposition $h=A+B$ on $4\times8$ (Appendix~\ref{app:methods}), separating $A$ into four disjoint row rings and bounding the unresolved tail via factorized local projectors across all $64$ symmetry blocks.}
\label{fig:tn-methods}
\end{figure*}

\subsection{Flat-flux reduction and variational torus states}
\label{subsec:wavefunctions}

\paragraph{Exact flat-flux basis and torus parity.}
Projecting onto the zero-flux sector $F_{i,y}=I$ reduces the Hilbert space from $3^{2M}$ to $3^{M+\delta}$ without approximation. Define the product $Z$-eigenbasis (computational basis) labeled by ternary strings $s\in\mathbb Z_3^{2M}$,
\begin{equation}
 |s\rangle=\bigotimes_{r=1}^{2M}|s_r\rangle,
 \qquad
 Z_r|s\rangle=\omega^{s_r}|s\rangle,
 \label{eq:comp-basis}
\end{equation}
and write physical Weyl operators as $W(x,z,c)=\omega^c X^x Z^z$ ($x,z\in\mathbb Z_3^{2M}$, $c\in\mathbb Z_3$), which act on computational basis states as phased shifts,
\begin{equation}
 W(x,z,c)|s\rangle=\omega^{c+z\cdot s}|s+x\bmod 3\rangle.
 \label{eq:weyl-shift}
\end{equation}
Because each plaquette-flux operator $F_{i,y}$ is a Weyl word, the flux group partitions these basis strings into disjoint shift orbits; normalizing the flat projection of one representative $|s_\alpha\rangle$ per orbit with nonzero projection,
\begin{equation}
 |s_\alpha;\mathrm{flat}\rangle
 =\frac{\Pi_{\mathrm{flat}}|s_\alpha\rangle}{\sqrt{\langle s_\alpha|\Pi_{\mathrm{flat}}|s_\alpha\rangle}},
\end{equation}
gives an exact orthonormal basis of $\mathcal H_{\mathrm{flat}}$.

Let $\mathcal B\subset\mathbb F_3^{4M}$ be the exponent span of the $3M$ elementary bonds and $\mathcal F\subset\mathcal B^\perp$ the face-flux span (of rank $M-\delta$). Because the only linear relation among elementary bonds is the even-by-even checkerboard mode of Eq.~\eqref{eq:checkerboard}, symplectic nondegeneracy gives
\begin{equation}
 \dim\mathcal B=3M-\delta,\quad
 \dim\mathcal B^\perp=M+\delta,\quad
 \dim(\mathcal B^\perp/\mathcal F)=2\delta.
 \label{eq:parity-commutant}
\end{equation}
Consequently, every even-by-even torus ($\delta=1$) carries an exact noncommuting pair of central winding loops $W_x,W_y$ obeying
\begin{equation}
 W_x^3=W_y^3=I,\qquad W_xW_y=\omega W_yW_x,
\end{equation}
which commute with every term in $H(U)$. The flat sector therefore factorizes algebraically as
\begin{equation}
 \mathcal H_{\mathrm{flat}}\simeq\mathbb C^3\otimes\mathcal H_{\mathrm n},
 \qquad
 H(U)=I_3\otimes H_{\mathrm n}.
\end{equation}
This exact threefold multiplicity is a microscopic center symmetry, not by itself dynamical topological order. Realizing the six-sector chiral Potts phase additionally requires an isolated dynamical doublet inside the neutral space $\mathcal H_{\mathrm n}$. Odd-period tori have $\delta=0$ and probe this neutral doublet directly without a charge triplet.

\paragraph{Coherent cylinder-MPS torus closures and RBM controls.}
On tori too large for exact diagonalization ($5\times5$ through $10\times5$, $6\times6$, and $7\times7$), we construct variational ground states in the reduced flat-sector coordinates by wrapping cylinder matrix product states (MPS) onto the torus [Fig.~\ref{fig:tn-methods}(a)]. Closing a finite cylinder segment diagonally on virtual bond index $a$ defines a basis state with amplitudes proportional to $\langle a|A_1^{s_1}\cdots A_N^{s_N}|a\rangle$, embedded isometrically into physical qutrits as $|\Psi_\alpha\rangle$. We then take coherent linear combinations $|\Psi(c)\rangle=\sum_\alpha c_\alpha|\Psi_\alpha\rangle$ and minimize the energy via the generalized Ritz eigenvalue problem
\begin{equation}
 \sum_{\beta} H_{\alpha\beta}c_\beta
 = E\sum_{\beta}G_{\alpha\beta}c_\beta,
 \label{eq:generalized-ritz}
\end{equation}
with Hamiltonian and overlap matrices
\begin{equation}
 H_{\alpha\beta}=\langle\Psi_\alpha|H(U)|\Psi_\beta\rangle,
 \qquad
 G_{\alpha\beta}=\langle\Psi_\alpha|\Psi_\beta\rangle.
\end{equation}
Retaining off-diagonal interference among closures is essential: for the positive width-five branch, $12$ diagonal closures selected on $5\times5$ transfer smoothly to longer tori ($6\times5$, $8\times5$, and $10\times5$).

As an independent variational check, we also test multiplicative end-column dressings,
\begin{equation}
 \Psi_f(q)=\mathcal N^{-1/2}\Psi_{\mathrm{raw}}(q)\,f_0(q_{C_0})\,f_{L_x-1}(q_{C_{L_x-1}}),
\end{equation}
optimized by Ritz projection and parameterized as complex restricted Boltzmann machines (RBMs), alongside standalone RBMs on $3\times3$ and $4\times4$. Crucially, the modular commutator $J$ never enters any energy optimization and serves strictly as an independent held-out diagnostic.

\subsection{Finite-volume spectral bounds}
\label{subsec:spectral-bounds}

Within a single exact charge copy $\mathcal H_{\mathrm n}$, let $E_0\le E_1\le E_2$ denote the lowest flat-sector energies, with neutral splitting $\delta_{01}=E_1-E_0$ and neutral gap $\Delta_{12}=E_2-E_1$. To prove a finite-volume physical gap above the low-energy doublet (six states on even-by-even tori), we combine three ingredients: (i) an upper bound $E_1<u$ from a two-state variational subspace, (ii) a certified lower bound $E_2>a$ on the third flat level, and (iii) a certified lower floor $L_f(U)$ on every nonflat flux sector. Together they guarantee
\begin{equation}
 \Delta_{\mathrm{phys}}>\min\bigl(a,L_f(U)\bigr)-u.
\end{equation}

To certify $E_2>a$, we add a positive rank-two penalty $\mu QQ^\dagger$ ($\mu>a-E_0$, e.g.\ $\mu=6$) projecting out the two trial ground states in their symmetry block; showing that every shifted symmetry block lies above $a$ proves $E_2>a$. On $3\times3$ and $4\times4$, this is verified deterministically via outward-rounded matrix enclosures. On $6\times4$, $4\times6$, and $4\times8$, where one charge copy reaches $3^{32}$ states, we split the flat Hamiltonian into two alternating layers of disjoint row rings, $h=A+B$ [Fig.~\ref{fig:tn-methods}(b)], and certify positivity across all symmetry sectors via a deterministic Schur-complement inertia check (Appendix~\ref{app:methods}). On odd-period tori ($4\times3$, $3\times4$, $5\times3$, $3\times5$), we use Chebyshev spectral counts with explicit arithmetic error margins and false-acceptance probability bounds $p_{\mathrm{fa}}$.

To control all nonflat flux sectors without enumerating them individually, we combine local patch decompositions of $H(0)$ with a volume-independent energy bound $\|D\|$ per flux defect (Appendix~\ref{app:methods}). For any flux pinning $U>\|D\|$, every sector with $n_f$ nonflat plaquettes lies at least $(U-\|D\|)n_f$ above the flat ground energy, fixing $L_f(U)$ uniformly in lattice size.

\subsection{Bulk modular commutator in the physical qutrit basis}
\label{subsec:modular-j}

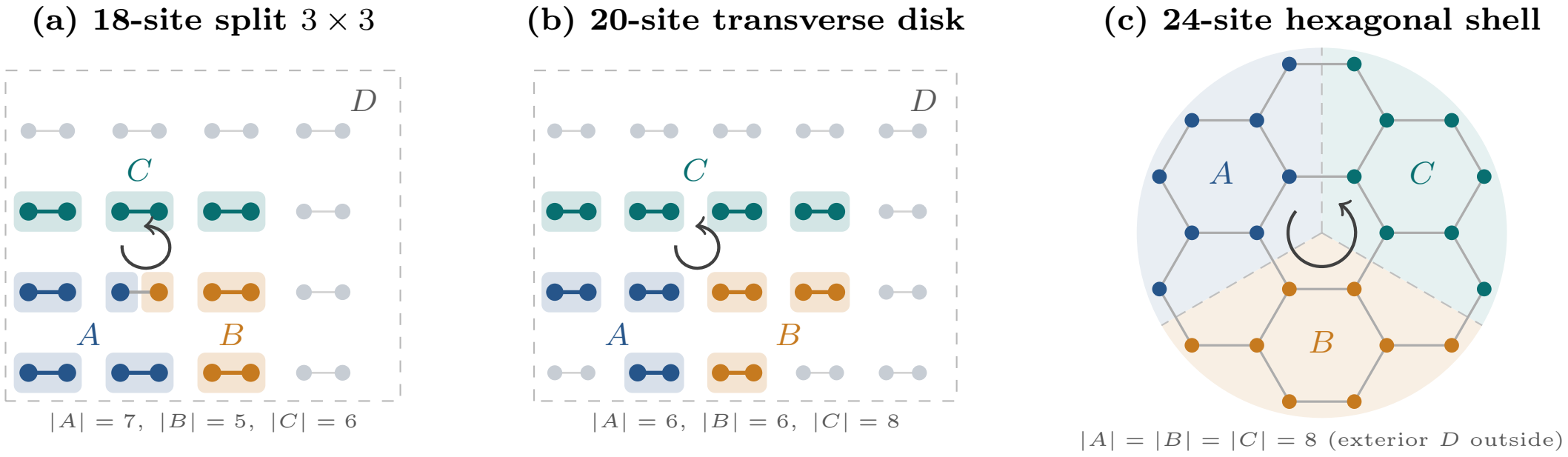
\begin{figure*}[t]
\centering
\definecolor{regA}{HTML}{26558A}
\definecolor{regB}{HTML}{C67A1F}
\definecolor{regC}{HTML}{086F70}
\definecolor{regD}{HTML}{9AA5B1}
\begin{tikzpicture}[every node/.style={font=\scriptsize}]
 \begin{scope}[x=0.82cm,y=0.72cm]
  \node[anchor=center,font=\footnotesize\bfseries] at (1.90,4.35) {(a) 18-site split $3\times3$};
  \draw[gray!55,dashed] (-0.25,-0.35) rectangle (4.05,3.75);
  \foreach \i/\y in {3/0,3/1,3/2,0/3,1/3,2/3,3/3}{
   \draw[gray!35,line width=0.5pt] (\i,\y)--({\i+0.42},\y);
   \fill[regD!55] (\i,\y) circle (2.0pt) ({\i+0.42},\y) circle (2.0pt);
  }
  \foreach \i/\y in {0/0,1/0,0/1}{
   \fill[regA!18,rounded corners=2pt] ({\i-0.16},{\y-0.25}) rectangle ({\i+0.58},{\y+0.25});
   \draw[regA,line width=1.0pt] (\i,\y)--({\i+0.42},\y);
   \fill[regA] (\i,\y) circle (2.3pt) ({\i+0.42},\y) circle (2.3pt);
  }
  \foreach \i/\y in {2/0,2/1}{
   \fill[regB!20,rounded corners=2pt] ({\i-0.16},{\y-0.25}) rectangle ({\i+0.58},{\y+0.25});
   \draw[regB,line width=1.0pt] (\i,\y)--({\i+0.42},\y);
   \fill[regB] (\i,\y) circle (2.3pt) ({\i+0.42},\y) circle (2.3pt);
  }
  \fill[regA!18,rounded corners=1.5pt] (0.84,0.75) rectangle (1.19,1.25);
  \fill[regB!20,rounded corners=1.5pt] (1.23,0.75) rectangle (1.58,1.25);
  \draw[gray!70,line width=0.8pt] (1,1)--(1.42,1);
  \fill[regA] (1,1) circle (2.3pt);
  \fill[regB] (1.42,1) circle (2.3pt);
  \foreach \i/\y in {0/2,1/2,2/2}{
   \fill[regC!18,rounded corners=2pt] ({\i-0.16},{\y-0.25}) rectangle ({\i+0.58},{\y+0.25});
   \draw[regC,line width=1.0pt] (\i,\y)--({\i+0.42},\y);
   \fill[regC] (\i,\y) circle (2.3pt) ({\i+0.42},\y) circle (2.3pt);
  }
  \node[regA,font=\footnotesize\bfseries] at (0.65,0.48) {$A$};
  \node[regB,font=\footnotesize\bfseries] at (2.21,0.48) {$B$};
  \node[regC,font=\footnotesize\bfseries] at (1.21,2.52) {$C$};
  \node[gray!70!black,font=\footnotesize\bfseries] at (3.65,3.38) {$D$};
  \draw[->,thick,black!75] (1.02,1.58) arc (175:455:0.26);
  \node[font=\tiny,gray!70!black] at (1.90,-0.62) {$|A|=7,\;|B|=5,\;|C|=6$};
 \end{scope}

 \begin{scope}[shift={(4.70cm,0)},x=0.74cm,y=0.72cm]
  \node[anchor=center,font=\footnotesize\bfseries] at (2.30,4.35) {(b) 20-site transverse disk};
  \draw[gray!55,dashed] (-0.25,-0.35) rectangle (4.85,3.75);
  \foreach \i/\y in {0/0,3/0,4/0,4/1,4/2,0/3,1/3,2/3,3/3,4/3}{
   \draw[gray!35,line width=0.5pt] (\i,\y)--({\i+0.40},\y);
   \fill[regD!55] (\i,\y) circle (1.9pt) ({\i+0.40},\y) circle (1.9pt);
  }
  \foreach \i/\y in {1/0,0/1,1/1}{
   \fill[regA!18,rounded corners=2pt] ({\i-0.16},{\y-0.25}) rectangle ({\i+0.56},{\y+0.25});
   \draw[regA,line width=1.0pt] (\i,\y)--({\i+0.40},\y);
   \fill[regA] (\i,\y) circle (2.2pt) ({\i+0.40},\y) circle (2.2pt);
  }
  \foreach \i/\y in {2/0,2/1,3/1}{
   \fill[regB!20,rounded corners=2pt] ({\i-0.16},{\y-0.25}) rectangle ({\i+0.56},{\y+0.25});
   \draw[regB,line width=1.0pt] (\i,\y)--({\i+0.40},\y);
   \fill[regB] (\i,\y) circle (2.2pt) ({\i+0.40},\y) circle (2.2pt);
  }
  \foreach \i/\y in {0/2,1/2,2/2,3/2}{
   \fill[regC!18,rounded corners=2pt] ({\i-0.16},{\y-0.25}) rectangle ({\i+0.56},{\y+0.25});
   \draw[regC,line width=1.0pt] (\i,\y)--({\i+0.40},\y);
   \fill[regC] (\i,\y) circle (2.2pt) ({\i+0.40},\y) circle (2.2pt);
  }
  \node[regA,font=\footnotesize\bfseries] at (0.75,0.48) {$A$};
  \node[regB,font=\footnotesize\bfseries] at (2.82,0.48) {$B$};
  \node[regC,font=\footnotesize\bfseries] at (1.70,2.52) {$C$};
  \node[gray!70!black,font=\footnotesize\bfseries] at (4.45,3.38) {$D$};
  \draw[->,thick,black!75] (1.46,1.58) arc (175:455:0.26);
  \node[font=\tiny,gray!70!black] at (2.30,-0.62) {$|A|=6,\;|B|=6,\;|C|=8$};
 \end{scope}

 \begin{scope}[shift={(11.55cm,1.25cm)},scale=0.58]
  \node[anchor=center,font=\footnotesize\bfseries] at (0,3.25) {(c) 24-site hexagonal shell};
  \fill[regA!10] (0,0)--(90:2.85) arc (90:210:2.85)--cycle;
  \fill[regB!12] (0,0)--(210:2.85) arc (210:330:2.85)--cycle;
  \fill[regC!10] (0,0)--(330:2.85) arc (330:450:2.85)--cycle;
  \draw[gray!50,densely dashed] (0,0)--(90:2.85) (0,0)--(210:2.85) (0,0)--(330:2.85);
  \foreach \ax/\ay/\bx/\by in {
    -2.0/1.732/-1.0/1.732, -2.0/1.732/-2.5/0.866, -0.5/2.598/0.5/2.598,
    -0.5/2.598/-1.0/1.732, -2.0/0.0/-1.0/0.0, -2.0/0.0/-2.5/0.866,
    -2.0/0.0/-2.5/-0.866, -0.5/0.866/0.5/0.866, -0.5/0.866/-1.0/1.732,
    -0.5/0.866/-1.0/0.0, 1.0/1.732/2.0/1.732, 1.0/1.732/0.5/2.598,
    1.0/1.732/0.5/0.866, -2.0/-1.732/-1.0/-1.732, -2.0/-1.732/-2.5/-0.866,
    -0.5/-0.866/0.5/-0.866, -0.5/-0.866/-1.0/0.0, -0.5/-0.866/-1.0/-1.732,
    1.0/0.0/2.0/0.0, 1.0/0.0/0.5/0.866, 1.0/0.0/0.5/-0.866,
    2.5/0.866/2.0/1.732, 2.5/0.866/2.0/0.0, -0.5/-2.598/0.5/-2.598,
    -0.5/-2.598/-1.0/-1.732, 1.0/-1.732/2.0/-1.732, 1.0/-1.732/0.5/-0.866,
    1.0/-1.732/0.5/-2.598, 2.5/-0.866/2.0/0.0, 2.5/-0.866/2.0/-1.732}{
   \draw[gray!65,line width=0.6pt] (\ax,\ay)--(\bx,\by);
  }
  \foreach \x/\y in {-2.5/0.866,-2.0/1.732,-1.0/1.732,-0.5/2.598,-2.5/-0.866,-2.0/0.0,-1.0/0.0,-0.5/0.866}{
   \fill[regA] (\x,\y) circle (3.2pt);
  }
  \foreach \x/\y in {-2.0/-1.732,-1.0/-1.732,-0.5/-0.866,0.5/-0.866,-0.5/-2.598,0.5/-2.598,1.0/-1.732,2.0/-1.732}{
   \fill[regB] (\x,\y) circle (3.2pt);
  }
  \foreach \x/\y in {0.5/2.598,0.5/0.866,1.0/1.732,2.0/1.732,1.0/0.0,2.0/0.0,2.5/0.866,2.5/-0.866}{
   \fill[regC] (\x,\y) circle (3.2pt);
  }
  \node[regA,font=\footnotesize\bfseries] at (-1.55,0.92) {$A$};
  \node[regB,font=\footnotesize\bfseries] at (0.0,-1.68) {$B$};
  \node[regC,font=\footnotesize\bfseries] at (1.55,0.92) {$C$};
  \draw[->,thick,black!75] (140:0.52) arc (140:420:0.52);
  \node[font=\tiny,gray!70!black] at (0,-3.20) {$|A|=|B|=|C|=8$ (exterior $D$ outside)};
 \end{scope}
\end{tikzpicture}
\caption{Physical honeycomb disk partitions $(A,B,C)$ used for the bulk modular commutator $J(A,B,C)$, with traced-out exterior $D$ in gray. Circular arrows mark the counterclockwise orientation around the central junction hexagon. (a) 18-site split $3\times3$ disk on $4\times4$, splitting cell $(1,1)$ between $A$ and $B$. (b) 20-site transverse disk on $5\times5$--$7\times7$ tori and infinite cylinders. (c) 24-site balanced hexagonal shell in the regular honeycomb embedding. Exact site coordinates are listed in Appendix~\ref{app:methods}.}
\label{fig:bulk-junction}
\end{figure*}

Because the reduced flat-sector coordinates are nonlocal in physical qutrits, tracing out encoded bond variables does not measure spatial entanglement. Instead, for any physical subregion $R$ we reconstruct $\rho_R=\Tr_{\bar R}|\Psi\rangle\langle\Psi|$ directly in the physical clock algebra,
\begin{equation}
 \rho_R=\frac{1}{3^{|R|}}\sum_{W_R}\langle\Psi|W_R^\dagger|\Psi\rangle\,W_R,
\end{equation}
retaining only flux-compatible regional Weyl words. Defining the modular Hamiltonian $K_R=-\log\rho_R$ on the support of $\rho_R$ (and zero on its kernel), the bulk modular commutator for a counterclockwise disk partition $(A,B,C)$ with nonempty exterior $D$ (Fig.~\ref{fig:bulk-junction}) is
\begin{equation}
 \begin{aligned}
  J(A,B,C)
  &=i\Tr\!\left[\rho_{ABC}\,[K_{AB}\otimes I_C,I_A\otimes K_{BC}]\right]\\
  &=-2\operatorname{Im}\langle K_{AB}\Psi\mid K_{BC}\Psi\rangle.
 \end{aligned}
 \label{eq:physical-j}
\end{equation}
Exchanging $A$ and $C$ or complex conjugating $|\Psi\rangle$ reverses $J$, whereas any real-valued $\rho_{ABC}$ gives $J=0$ identically. In the large-region bulk regime of a chiral topological ground state~\cite{KSAA2022chiral},
\begin{equation}
 J(A,B,C)\longrightarrow\frac{\pi c_-}{3}=\frac{4\pi}{15}\simeq 0.837758.
 \label{eq:j-target}
\end{equation}
Because spurious nonzero values can arise outside the physical assumptions of Eq.~\eqref{eq:j-target}~\cite{GassLevin2024spurious}, we test region size, translation, orientation, regulator dependence, and variational accuracy explicitly.

Evaluating Eq.~\eqref{eq:physical-j} on $20$- or $24$-qutrit disks ($3^{24}\approx2.8\times10^{11}$ states) would be impossible by direct partial trace. Instead, our algorithm (detailed in Appendix~\ref{app:large-disk-j}) proceeds in three steps:
\begin{itemize}
 \item \emph{Flux-orbit compression:} Exact zero-flux conservation inside $R$ splits global coordinates into exterior backgrounds $s$ and small flux-preserving local moves $x$, writing $\rho_R=\sum_s|\phi_s\rangle\langle\phi_s|$ in compact block-diagonal form.
 \item \emph{$20$-site disks:} We sum the full disk orbit exactly---deterministically on cylinders via MPS environment contractions, or on periodic tori over reweighted independent Born-MPS background draws with delete-one jackknife bias estimation.
 \item \emph{$24$-site hexagon:} We bypass $\rho_{ABC}$ altogether using the overlap form in Eq.~\eqref{eq:physical-j}, fitting and freezing the $16$-site operators $K_{AB}$ and $K_{BC}$ on a training batch before evaluating $u(q)=(K_{AB}\Psi)(q)$ and $v(q)=(K_{BC}\Psi)(q)$ on fresh held-out draws.
\end{itemize}

\subsection{Winding cuts, center factorization, and three-cut phases}
\label{subsec:winding-cuts}

\begin{figure}[tbp]
\centering
\definecolor{wBlue}{HTML}{26558A}
\definecolor{wTeal}{HTML}{086F70}
\definecolor{wPlum}{HTML}{8C405B}
\begin{tikzpicture}[x=0.80cm,y=0.80cm,every node/.style={font=\footnotesize}]
 \begin{scope}
  \fill[wBlue!16] (0,0.85) rectangle (2.5,1.65);
  \draw[wBlue,thick,->] (0,1.25)--(2.5,1.25);
  \draw (0,0) rectangle (2.5,2.5);
  \node[wBlue,font=\scriptsize] at (1.25,1.50) {$W_x$};
  \node at (1.25,-0.38) {$x$ cut};
 \end{scope}
 \begin{scope}[xshift=2.85cm]
  \fill[wTeal!16] (0.85,0) rectangle (1.65,2.5);
  \draw[wTeal,thick,->] (1.25,0)--(1.25,2.5);
  \draw (0,0) rectangle (2.5,2.5);
  \node[wTeal,font=\scriptsize] at (1.52,1.25) {$W_y$};
  \node at (1.25,-0.38) {$y$ cut};
 \end{scope}
 \begin{scope}[xshift=5.70cm]
  \begin{scope}
   \clip (0,0) rectangle (2.5,2.5);
   \foreach \k in {0,2.5,5}{
    \fill[wPlum!16] (-0.5,{\k+0.88})--(3,{\k-2.62})
      --(3,{\k-3.38})--(-0.5,{\k+0.12})--cycle;
   }
   \draw[wPlum,thick,->] (0,2.5)--(2.5,0);
  \end{scope}
  \draw (0,0) rectangle (2.5,2.5);
  \node[wPlum,font=\scriptsize] at (1.72,1.54) {$W_d$};
  \node at (1.25,-0.38) {$d=x-y$ cut};
 \end{scope}
 \draw[->] (-0.38,0.12)--(-0.38,0.62) node[above,font=\scriptsize] {$y$};
 \draw[->] (-0.38,0.12)--(0.0,0.12) node[below left,font=\scriptsize] {$x$};
\end{tikzpicture}
\caption{Primitive winding annuli on the periodic torus. Each strip supports a unique center loop generator ($W_x,W_y,W_d$ with $W_xW_y^\dagger=\omega W_d$). Overlaps between the $x$ and $y$ MES bases probe the modular $S$ matrix, while the third cut $d=x-y$ probes relative twist phases via the cyclic invariant $\mathcal B_{abc}$.}
\label{fig:winding-cuts}
\end{figure}
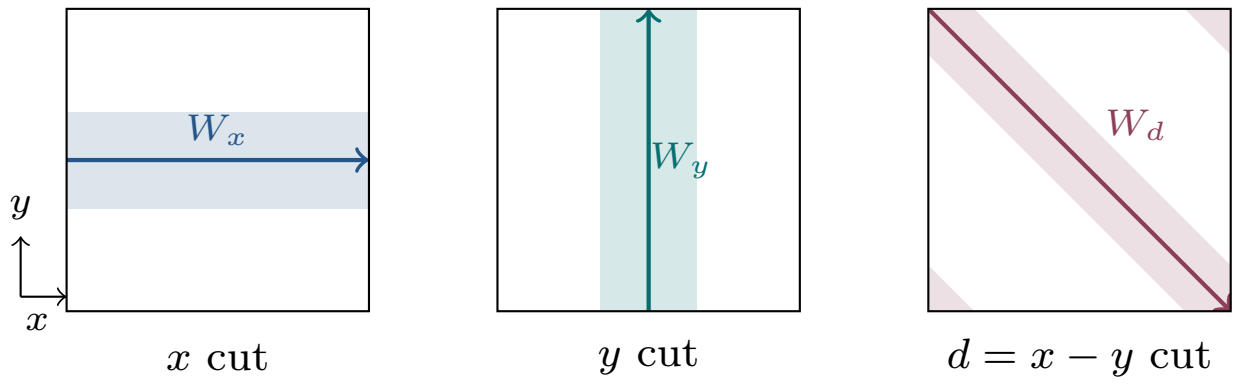

To extract the modular $S$ matrix and relative topological spins from the six-state torus manifold, we construct minimum-entanglement states (MESs)~\cite{mes} on three noncontractible winding strips along $x$, $y$, and $d=x-y$ (Fig.~\ref{fig:winding-cuts}).

On an even-by-even torus, each primitive strip $\mu\in\{x,y,d\}$ supports a unique independent center loop generator. In the convention $W(a,b)=\omega^{2ab}X^aZ^b$ acting on the exact charge factor $\mathbb C^3$, the origin-zero representatives have effective charge actions $W_x=W(1,0)$, $W_y=W(1,2)$, and $W_d=W(0,1)$, obeying
\begin{equation}
 W_x W_y^\dagger=\omega W_d,
 \label{eq:three-loop}
\end{equation}
audited explicitly on $2\times2$, $4\times4$, and $6\times6$ (Appendix~\ref{app:methods}). Because every strip algebra factorizes as $\mathcal D_3(W_\mu)\otimes\mathcal A_\mu$ (diagonal in the $W_\mu$ eigenbasis $|a\rangle$ times an algebra $\mathcal A_\mu$ acting on the neutral space), the annular von Neumann entropy of a superposition $\sum_a\sqrt{p_a}|a\rangle|v_a\rangle$ splits cleanly as
\begin{equation}
 S_R=-\sum_a p_a\log p_a+\sum_a p_a S_R(v_a).
\end{equation}
Consequently, definite $W_\mu$ eigenstates automatically minimize the charge contribution, and MES minimization reduces to an independent unitary search strictly within the two-dimensional neutral subspace (without inputting any target $S$ matrix). For any disk $R$ whose exterior supports both $W_x$ and $W_y$ (including the $4\times4$ split disk), Schur's lemma further ensures $\rho_R(W\Psi)=\rho_R(\Psi)$, so all three charge copies of a neutral state yield identical bulk $J$.

Denoting the MES basis on cut $\mu\in\{x,y,d\}$ by $\{|\Xi_a^{(\mu)}\rangle\}$ and overlaps by $M^{\mu\nu}_{ab}=\langle\Xi_a^{(\mu)}|\Xi_b^{(\nu)}\rangle$, the perpendicular overlap $M^{xy}$ compares directly with the factorized modular $S$ matrix of Eq.~\eqref{eq:modular-S}, whose nontrivial dynamical entry is the neutral vacuum-row ratio $\varphi=(1+\sqrt5)/2$. Because a real Fibonacci $S$ block cannot distinguish its mirror, we also evaluate the rephasing-invariant three-cut Bargmann products~\cite{ZhangGroverVishwanath2015}
\begin{equation}
 \mathcal B_{abc}=\tr(P^x_a P^y_b P^d_c)=M^{xy}_{ab}M^{yd}_{bc}M^{dx}_{ca},
 \label{eq:bargmann}
\end{equation}
where $P^\mu_a=|\Xi_a^{(\mu)}\rangle\langle\Xi_a^{(\mu)}|$. On the exact charge qutrit alone, the permutation- and rephasing-invariant sum evaluates to
\begin{equation}
 \sum_{a,b,c}(\mathcal B^{\mathrm{charge}}_{abc})^3=-\frac{i}{3\sqrt3},
 \label{eq:charge-bargmann}
\end{equation}
fixing microscopic orientation independently of any neutral Hamiltonian. Under consistent oriented sector labeling, the $x-y$ neutral cut compares with the predicted inverse Fibonacci twist phase $-4\pi/5$ (Appendix~\ref{app:modular-data}); we emphasize that this three-cut comparison avoids braided partial-translation ambiguities and does not by itself implement an adiabatic Dehn twist or physical momentum polarization~\cite{TuZhangQi2013,CincioVidal2013}.

\section{Results}
\label{sec:results}

Table~\ref{tab:summary} summarizes our principal finite-volume diagnostics at the unequal-weight couplings of Eq.~\eqref{eq:uneq-params}. Below we detail the endpoint-filter mechanism, finite-volume spectral certificates, physical bulk modular commutator, and three-cut winding overlaps.

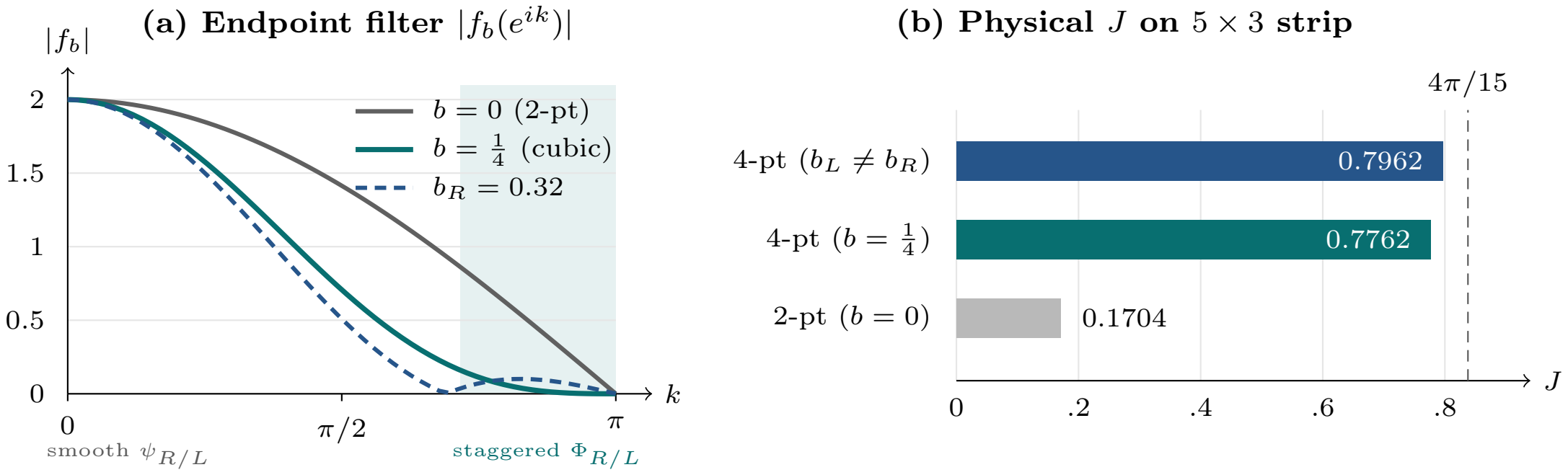
\begin{figure*}[t]
\centering
\definecolor{fTeal}{HTML}{086F70}
\definecolor{fBlue}{HTML}{26558A}
\begin{tikzpicture}[every node/.style={font=\scriptsize}]
 \begin{scope}[x=1.60cm,y=1.35cm]
  \node[anchor=west,font=\footnotesize\bfseries] at (0.35,2.52) {(a) Endpoint filter $|f_b(e^{ik})|$};
  \fill[fTeal!10] (2.25,0) rectangle (3.1416,2.10);
  \foreach \y in {0,0.5,1,1.5,2}{
   \draw[gray!20] (0,\y)--(3.1416,\y);
   \node[anchor=east] at (-0.06,\y) {\y};
  }
  \draw[->] (0,0)--(3.35,0) node[right] {$k$};
  \draw[->] (0,0)--(0,2.22) node[above] {$|f_b|$};
  \foreach \x/\lab in {0/{$0$},1.5708/{$\pi/2$},3.1416/{$\pi$}}{
   \draw (\x,0)--(\x,-0.05);
   \node[anchor=north] at (\x,-0.07) {\lab};
  }
  \node[anchor=north,font=\tiny,gray!70!black] at (0.35,-0.25) {smooth $\psi_{R/L}$};
  \node[anchor=north,font=\tiny,text=fTeal] at (2.75,-0.25) {staggered $\Phi_{R/L}$};
  \draw[gray!75!black,line width=1.15pt,domain=0:3.1416,samples=60]
    plot (\x,{abs(2*cos(0.5*\x r))});
  \draw[fTeal,line width=1.35pt,domain=0:3.1416,samples=60]
    plot (\x,{abs(0.5*cos(1.5*\x r)+1.5*cos(0.5*\x r))});
  \draw[fBlue,densely dashed,line width=1.1pt,domain=0:3.1416,samples=60]
    plot (\x,{abs(0.64*cos(1.5*\x r)+1.36*cos(0.5*\x r))});
  \draw[gray!75!black,line width=1.15pt] (1.65,1.92)--(1.98,1.92);
  \node[anchor=west] at (2.02,1.92) {$b=0$ (2-pt)};
  \draw[fTeal,line width=1.35pt] (1.65,1.66)--(1.98,1.66);
  \node[anchor=west] at (2.02,1.66) {$b=\tfrac14$ (cubic)};
  \draw[fBlue,densely dashed,line width=1.1pt] (1.65,1.40)--(1.98,1.40);
  \node[anchor=west] at (2.02,1.40) {$b_R=0.32$};
 \end{scope}

 \begin{scope}[shift={(8.15cm,0.12cm)},x=5.6cm,y=0.72cm]
  \node[anchor=west,font=\footnotesize\bfseries] at (-0.12,4.55) {(b) Physical $J$ on $5\times3$ strip};
  \foreach \x in {0,.2,.4,.6,.8}{
   \draw[gray!20] (\x,0)--(\x,3.45);
   \node[anchor=north,font=\scriptsize] at (\x,-.07) {\x};
  }
  \draw[->] (0,0)--(.94,0) node[right] {$J$};
  \draw[densely dashed,black!65] (.837758,0)--(.837758,3.45);
  \node[anchor=south,font=\scriptsize] at (.837758,3.45) {$4\pi/15$};
  \fill[gray!55] (0,.55) rectangle (.170386,1.05);
  \fill[fTeal] (0,1.55) rectangle (.776202,2.05);
  \fill[fBlue] (0,2.55) rectangle (.796215,3.05);
  \node[anchor=east] at (-.02,.8) {2-pt ($b=0$)};
  \node[anchor=east] at (-.02,1.8) {4-pt ($b=\tfrac14$)};
  \node[anchor=east] at (-.02,2.8) {4-pt ($b_L\ne b_R$)};
  \node[anchor=west,font=\scriptsize] at (.185,.8) {0.1704};
  \node[anchor=east,text=white,font=\scriptsize] at (.765,1.8) {0.7762};
  \node[anchor=east,text=white,font=\scriptsize] at (.785,2.8) {0.7962};
 \end{scope}
\end{tikzpicture}
\caption{Microscopic endpoint filtering and chiral response at $g=0.85$. (a) Momentum-space magnitude $|f_b(e^{ik})|$ of Eq.~\eqref{eq:filter-poly}: four-endpoint weights ($b=1/4$ solid teal, $b_L=0.24$ nearly indistinguishable, $b_R=0.32$ dashed blue) suppress the staggered $\Phi_{R/L}$ window near $k=\pi$ while preserving $|f_b(1)|=2$ at $k=0$. (b) Corresponding physical modular commutator $J$ on the 16-site $4\times2$ strip of the $5\times3$ torus (first two bars at $\zeta=1$; third bar at Eq.~\eqref{eq:uneq-params}).}
\label{fig:results-filter}
\end{figure*}

\begin{table}[tbp]
\centering
\caption{Principal finite-volume diagnostics for the four-endpoint Hamiltonian of Eq.~\eqref{eq:uneq-params}. Parentheses on the 24-site $J$ indicate jackknife sampling uncertainty at fixed contracted marginals. None of these entries is a thermodynamic extrapolation.}
\label{tab:summary}
\begin{ruledtabular}
\begin{tabular}{llll}
Diagnostic & System & Value & Method \\
\hline
Splitting $\delta_{01}$ & $3\times3$, $U\ge4$ & $0.035358$ & Enclosure \\
6-state gap & $4\times4$, $U\ge3$ & $\simeq 2.172365$ & Enclosure \\
Physical $J$ & $4\times4$, 18-site & $0.789628$ & ED \\
Physical $J$ & $6\times5$, 24-site & $0.81866(211)$ & Var.\ samp. \\
Overlap $\tan\vartheta$ & $4\times4$ & $1.613468$ & ED \\
Neutral phase & $4\times4$ & $-0.797397\pi$ & ED \\
\end{tabular}
\end{ruledtabular}
\end{table}

\subsection{Endpoint filtering and robustness across weights}
\label{subsec:results-filter}

Although the two-endpoint bridge already opens a $4\times4$ flat neutral gap ($E_2-E_1=1.174824$ at $g=0.60,\zeta=1$), its physical chiral response at $g=0.85,\zeta=1$ on the $5\times3$ strip is only $J=0.170386$ [Fig.~\ref{fig:results-filter}(b)]. Switching to the symmetric four-endpoint filter $b_L=b_R=1/4$ [cubic zero at $k=\pi$, Fig.~\ref{fig:results-filter}(a)] raises $J$ by $+0.605816$ to $0.776202$, immediately approaching $4\pi/15\simeq0.8378$.

Crucially, this chiral phase behavior is not fine-tuned to Eq.~\eqref{eq:uneq-params}. Table~\ref{tab:sym-vs-adj} compares the natural symmetric four-endpoint model of Eq.~\eqref{eq:sym-params} against Eq.~\eqref{eq:uneq-params} across all seven ED tori. Both points yield nearly identical $4\times4$ split-disk commutators ($0.788344$ vs.\ $0.789628$) and large neutral gaps ($\Delta_{12}\gtrsim2.14$ everywhere; $2.256984$ vs.\ $2.172365$ on $4\times4$). Moreover, the two $4\times4$ neutral ground-state subspaces have principal-angle cosines $0.99822$ and $0.99809$, and min--max interpolation guarantees $\Delta_{12}>2.16$ along the entire linear path between them on $4\times4$.

\begin{table*}[t]
\centering
\caption{Exact-diagonalization comparison between the symmetric four-endpoint Hamiltonian of Eq.~\eqref{eq:sym-params} and the unequal-weight Hamiltonian of Eq.~\eqref{eq:uneq-params} at $g=0.85$. Full momentum coverage on symmetric $6\times3$ was not completed (the transverse $(0,1)$ sector gives $E_2-E_1\le2.300083$).}
\label{tab:sym-vs-adj}
\begin{ruledtabular}
\begin{tabular}{llrrrrrr}
 & & \multicolumn{3}{c}{Symmetric $(1/4,1/4,1)$} & \multicolumn{3}{c}{Unequal $(0.24,0.32,0.98)$} \\
\cline{3-5}\cline{6-8}
Torus & Primary cut & $J$ & $\delta_{01}$ & $\Delta_{12}$ & $J$ & $\delta_{01}$ & $\Delta_{12}$ \\
\hline
$3\times3$ & quadrant       & 0.612406 & 0.013473 & 2.297060 & 0.626771 & 0.035358 & 2.210271 \\
$4\times3$ & $3\times2$     & 0.722175 & 0.015844 & 2.297249 & 0.724216 & 0.010827 & 2.236491 \\
$3\times4$ & $2\times3$     & 0.700176 & 0.009727 & 2.258873 & 0.690084 & 0.051149 & 2.139900 \\
$5\times3$ & $4\times2$     & 0.776202 & 0.017205 & 2.299479 & 0.796215 & 0.002766 & 2.244844 \\
$3\times5$ & $2\times3$     & 0.701935 & 0.008823 & 2.270938 & 0.690622 & 0.062980 & 2.149466 \\
$4\times4$ & split $3\times3$ & 0.788344 & 0.009973 & 2.256984 & 0.789628 & 0.016785 & 2.172365 \\
$6\times3$ & $4\times2$     & 0.776156 & 0.020064 & ---      & 0.796604 & 0.003578 & 2.244904 \\
\end{tabular}
\end{ruledtabular}
\end{table*}

\subsection{Finite-volume spectroscopy and flux stability}
\label{subsec:results-spectra}

\begin{figure*}[t]
\centering
\definecolor{sBlue}{HTML}{26558A}
\definecolor{sTeal}{HTML}{086F70}
\definecolor{sPlum}{HTML}{8C405B}
\definecolor{sAmber}{HTML}{976019}
\begin{tikzpicture}[every node/.style={font=\scriptsize}]
 \begin{scope}[x=1.0cm,y=0.68cm]
  \node[anchor=west,font=\footnotesize\bfseries] at (0.35,7.15) {(a) $4\times4$ spectrum ($U=10$)};
  \draw[->] (0,-0.25)--(0,6.45) node[above] {$E-E_0$};
  \foreach \y in {0,1,2,3,4,5,6}{
   \draw (0,\y)--(-0.08,\y);
   \node[anchor=east] at (-0.10,\y) {\y};
  }
  \fill[sAmber!15] (0.20,5.579) rectangle (3.55,6.25);
  \draw[sAmber,line width=1.1pt,densely dashed] (0.20,5.579)--(3.55,5.579);
  \node[sAmber,font=\tiny\bfseries] at (1.88,5.92) {nonflat flux floor ($n_f\geq2$)};
  \node[sAmber,anchor=west,font=\tiny] at (3.60,5.579) {$\geq5.58$};
  \fill[sBlue!10] (0.20,2.189) rectangle (3.55,3.20);
  \foreach \xc in {0.65,1.65,2.65}{
   \draw[sBlue,line width=1.2pt] (\xc-0.30,2.189)--(\xc+0.30,2.189);
  }
  \node[sBlue,font=\tiny] at (1.88,2.75) {flat neutral excitations};
  \node[anchor=east,font=\tiny,gray!70!black] at (0.32,-0.32) {$W_x$:};
  \foreach \xc/\lab in {0.65/1,1.65/\omega,2.65/\omega^2}{
   \draw[sTeal,line width=1.25pt] (\xc-0.30,0.00)--(\xc+0.30,0.00);
   \draw[sTeal,line width=1.25pt] (\xc-0.30,0.14)--(\xc+0.30,0.14);
   \node[font=\tiny,gray!70!black] at (\xc,-0.32) {$\lab$};
  }
  \draw[<->,sPlum,thick] (3.22,0.14)--(3.22,2.189);
  \node[anchor=west,sPlum,align=left,font=\tiny\bfseries] at (3.30,1.16) {$\Delta_{12}\simeq2.1724$\\(certified)};
  \node[anchor=west,sTeal,align=left,font=\tiny] at (3.30,0.07) {6-state manifold\\$\delta_{01}=0.0168$};
 \end{scope}

 \begin{scope}[shift={(5.75cm,0)},x=0.80cm,y=0.95cm]
  \node[anchor=west,font=\footnotesize\bfseries] at (0.95,5.12) {(b) Finite-volume gaps and certified bounds};
  \foreach \y in {0,1,2,3,4}{
   \draw[gray!20] (0.4,\y)--(10.5,\y);
   \node[anchor=east] at (0.30,\y) {\y};
  }
  \draw[->] (0.4,0)--(10.7,0);
  \draw[->] (0.4,0)--(0.4,4.60) node[above] {$\Delta$};
  \draw[densely dashed,gray!70] (0.4,2.1724)--(10.5,2.1724);
  \node[anchor=north,font=\tiny,gray!75!black] at (4.0,2.08) {$4\times4$ gap ($2.1724$)};
  \foreach \x/\lab in {1/{$3{\times}3$},2/{$4{\times}3$},3/{$3{\times}4$},4/{$5{\times}3$},
                       5/{$3{\times}5$},6/{$4{\times}4$},7/{$6{\times}3$},8/{$6{\times}4$},
                       9/{$4{\times}6$},10/{$4{\times}8$}}{
   \draw (\x,0)--(\x,-0.07);
   \node[anchor=north,font=\tiny,rotate=30] at (\x-0.12,-0.10) {\lab};
  }
  \foreach \x/\v in {1/2.2971,2/2.2972,3/2.2589,4/2.2995,5/2.2709,6/2.2570}{
   \draw[sTeal,fill=sTeal!25] (\x,\v) ++(0,2.3pt)--++(2.3pt,-2.3pt)--++(-2.3pt,-2.3pt)--++(-2.3pt,2.3pt)--cycle;
  }
  \foreach \x/\v in {1/2.2103,2/2.2365,3/2.1399,4/2.2448,5/2.1495,6/2.1724,7/2.2449}{
   \fill[sBlue] (\x,\v) circle (2.1pt);
  }
  \foreach \x/\lo/\hi in {8/0.9121/3.0298,9/0.6991/2.9380,10/0.5230/4.1272}{
   \fill[sPlum!18] (\x-0.16,\lo) rectangle (\x+0.16,\hi);
   \draw[sPlum,line width=1.1pt] (\x,\lo)--(\x,\hi);
   \draw[sPlum,line width=1.1pt] (\x-0.18,\lo)--(\x+0.18,\lo) (\x-0.18,\hi)--(\x+0.18,\hi);
  }
  \foreach \x/\v in {9/2.046,9/2.297,10/2.077,10/2.602}{
   \draw[sBlue,fill=white,line width=0.8pt] (\x,\v) ++(-1.9pt,-1.9pt) rectangle ++(3.8pt,3.8pt);
  }
  \draw[sTeal,fill=sTeal!25] (0.95,4.18) ++(0,2.2pt)--++(2.2pt,-2.2pt)--++(-2.2pt,-2.2pt)--++(-2.2pt,2.2pt)--cycle;
  \node[anchor=west,font=\tiny] at (1.18,4.18) {ED $\Delta_{12}$, sym.};
  \fill[sBlue] (0.95,3.84) circle (2.0pt);
  \node[anchor=west,font=\tiny] at (1.18,3.84) {ED $\Delta_{12}$, unequal};
  \draw[sPlum,line width=1.1pt] (0.83,3.50)--(1.07,3.50);
  \node[anchor=west,font=\tiny] at (1.18,3.50) {Certified $\Delta_{\mathrm{phys}}$ ($U=10$)};
  \draw[sBlue,fill=white,line width=0.8pt] (0.95,3.16) ++(-1.8pt,-1.8pt) rectangle ++(3.6pt,3.6pt);
  \node[anchor=west,font=\tiny] at (1.18,3.16) {Ritz neutral spacings};
 \end{scope}
\end{tikzpicture}
\caption{Finite-volume spectral isolation. (a) Low-energy $4\times4$ spectrum at $U=10$: three exact charge copies ($W_x=1,\omega,\omega^2$) of the neutral doublet ($\delta_{01}=0.0168$, vertically exaggerated) form an isolated six-state ground manifold separated by $\Delta_{12}\simeq2.1724$ from higher flat levels and by $\ge5.58$ from all nonflat flux sectors. (b) Exact neutral gaps $\Delta_{12}$ for symmetric (teal diamonds) and unequal (blue circles) weights alongside deterministic certified physical-gap intervals (plum bars) and Ritz neutral spacings (open squares) on $6\times4$, $4\times6$, and $4\times8$ at $U=10$.}
\label{fig:results-spectra}
\end{figure*}
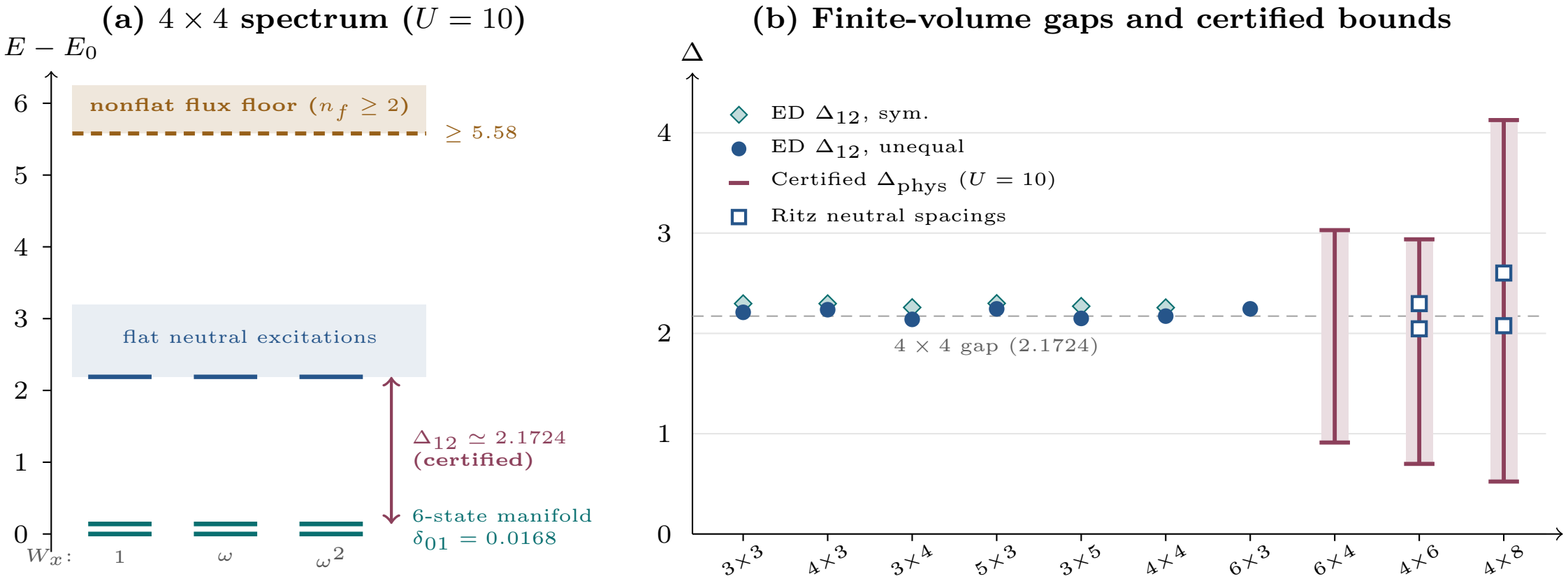

Table~\ref{tab:spectra} and Fig.~\ref{fig:results-spectra} present our finite-volume spectroscopy and independent physical gap certificates for Eq.~\eqref{eq:uneq-params}. On width-two tori with the other period $4,6,8$ in either orientation, $\Delta_{12}\in[2.1602,2.1875]$. On $4\times4$, the first three flat energies in one charge copy are
\begin{equation}
 \begin{aligned}
  E_0&=-46.060931,\qquad E_1=-46.044147,\\
  E_2&=-43.871781,
 \end{aligned}
\end{equation}
giving internal splitting $\delta_{01}=0.016785$ ($0.77\%$ of $\Delta_{12}$), with three exact charge copies per level. Deterministic residual and count enclosures together with the nonflat floor at $U\ge3$ certify the gap above all six lowest states to nine digits:
\begin{equation}
 2.1723654444<\Delta_{\mathrm{phys}}<2.1723654486
 \quad(4\times4,\;U\ge3).
\end{equation}
On $3\times3$ ($U\ge4$), the deterministic enclosure gives $\Delta_{\mathrm{phys}}\in[2.2102705377,2.2102705378]$. On the larger even-by-even rectangles at $U=10$, the two-layer Schur-complement count (Appendix~\ref{app:methods}) deterministically certifies $\Delta_{\mathrm{phys}}>0.912$ on $6\times4$, $>0.699$ on $4\times6$, and $>0.523$ on $4\times8$ (covering all $3^{32}$ states in one flat charge copy: $E_2>-91.197560$ vs.\ $E_1\le-91.720581$). All three certified intervals contain the $4\times4$ gap.

\begin{table*}[t]
\centering
\caption{Spacings $\delta_{01}$ and $\Delta_{12}$ from exact diagonalization in one flat charge copy at Eq.~\eqref{eq:uneq-params}, together with certified physical gaps $\Delta_{\mathrm{phys}}$ above the low pair (six states on even-by-even tori). Parentheses give outward-rounded deterministic intervals; $p_{\mathrm{fa}}$ bounds the false-acceptance probability of randomized Chebyshev counts.}
\label{tab:spectra}
\begin{ruledtabular}
\begin{tabular}{lrrrcc}
Torus & $\delta_{01}$ & $\Delta_{12}$ & Certified $\Delta_{\mathrm{phys}}$ & $U$ & $p_{\mathrm{fa}}$ bound \\
\hline
$3\times3$ & 0.035358 & 2.210271 & $\simeq 2.21027054$ & $\ge4$ & deterministic \\
$4\times3$ & 0.010827 & 2.236491 & $>2.015$ & $\ge4$ & $4.83\times10^{-14}$ \\
$3\times4$ & 0.051149 & 2.139900 & $>1.93$ & $\ge4$ & $4.83\times10^{-14}$ \\
$3\times5$ & 0.062980 & 2.149466 & $>1.615$ & $\ge5$ & $8.83\times10^{-6}$ \\
$5\times3$ & 0.002766 & 2.244844 & $>2.02$ & $\ge5$ & $9.81\times10^{-6}$ \\
$4\times4$ & 0.016785 & 2.172365 & $\simeq 2.1723654$ & $\ge3$ & deterministic \\
$6\times3$ & 0.003578 & 2.244904 & --- & --- & --- \\
$6\times4$ & --- & --- & $(0.912068,\,3.02984)$ & $10$ & deterministic \\
$4\times6$ & --- & --- & $(0.699113,\,2.93795)$ & $10$ & deterministic \\
$4\times8$ & --- & --- & $(0.523021,\,4.12715)$ & $10$ & deterministic \\
\end{tabular}
\end{ruledtabular}
\end{table*}

\paragraph{Flux-sector stability.}
Even without pinning ($U=0$), exhaustive enumeration of all $3^9$ flux sectors on $3\times3$ confirms that the flat sector is the unique global ground sector with physical gap $0.618027$ (symmetric) and $0.583346$ (unequal); on $4\times3$, the unpinned gap lies in $[0.23632,0.60067]$. At $U=10$, our local-twist norm certificate (Appendix~\ref{app:methods}) proves uniformly for all $L_x\ge4, L_y\ge3$ that every sector with $n_f$ nonflat plaquettes lies at least $2.789257\,n_f$ ($3.02949\,n_f$ for symmetric weights) above the flat ground energy. Because even-by-even tori require $n_f\ge2$, every nonflat state lies at least $5.579$ above $E_0$, forcing $\Delta_{\mathrm{phys}}=\Delta_{12}$ on $6\times4$, $4\times6$, and $4\times8$. Patch bounds likewise place all nonflat levels $>1.943$ above $E_2$ on $5\times5$, $>3.312$ above $E_1$ on $6\times5$, $>1.543$ above $E_0$ on $10\times5$, and $>11.428$ above the sixth physical state on $6\times6$ ($E_1\le-103.054$ vs.\ nonflat floor $-91.6263$).

\paragraph{Size dependence.}
Single-layer ring-product Ritz trials give neutral spacings of $2.046$ ($4\times6$) and $2.077$ ($4\times8$), while translated ring-product bases give $2.297$ and $2.602$, respectively; on $6\times6$, three trial states built from two cylinder wavefunctions give $3.00$. Combining the certified even-torus energy-density floor $E_0/(L_xL_y)\ge-2.901584$ with third-level trials gives one-sided upper bounds $\Delta_{12}<4.559$ ($8\times4$), $4.422$ ($6\times6$), and $4.756$ ($8\times6$). The internal splitting $\delta_{01}$ varies non-monotonically across the ED tori, and two-state Ritz estimates on $6\times6$ ($0.106$) and $7\times7$ ($0.276$, with trial residual norm $\approx1.43$) are limited by variational error. Establishing the thermodynamic scaling of $\delta_{01}$ and $\Delta_{12}$ as both periods diverge remains an open problem.

\subsection{Bulk modular commutator}
\label{subsec:results-j}

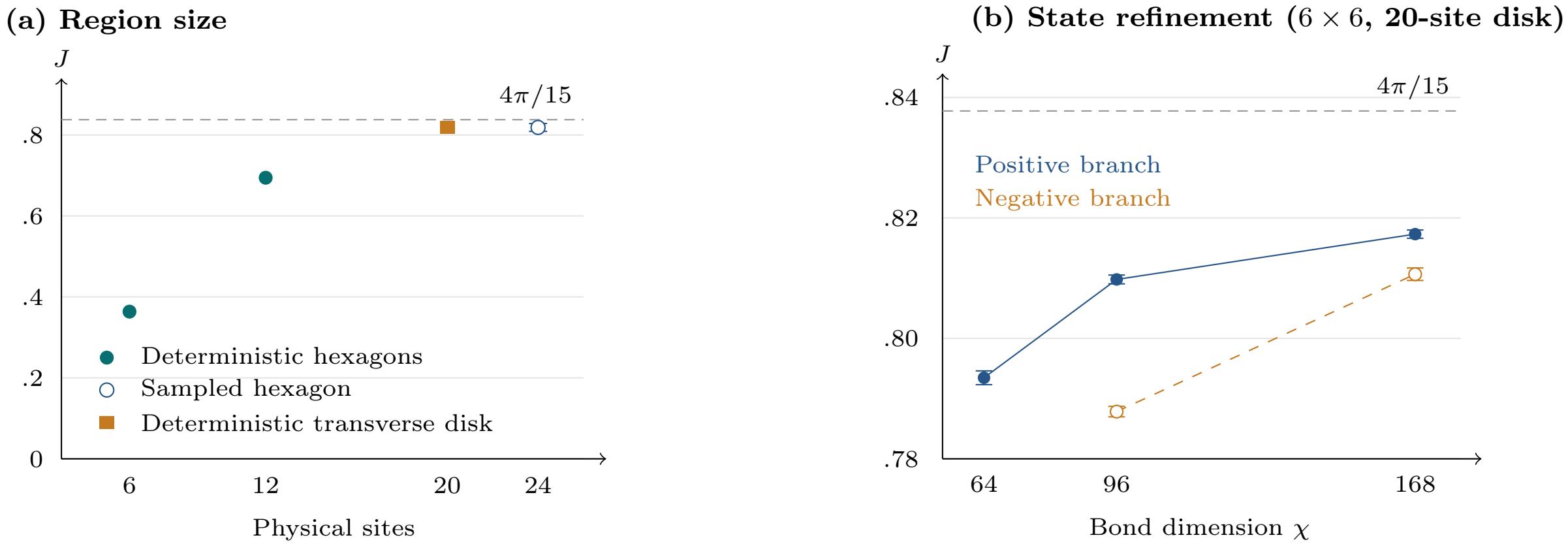
\begin{figure*}[t]
\centering
\definecolor{jTeal}{HTML}{086F70}
\definecolor{jBlue}{HTML}{26558A}
\definecolor{jAmber}{HTML}{C67A1F}
\begin{tikzpicture}[every node/.style={font=\scriptsize}]
 \begin{scope}[x=.23cm,y=4.1cm]
  \node[anchor=west,font=\footnotesize\bfseries] at (0,1.08) {(a) Region size};
  \foreach \v in {0,.2,.4,.6,.8}{
   \draw[gray!20] (3,\v)--(26,\v);
   \node[anchor=east] at (2.7,\v) {\v};
  }
  \draw[->] (3,0)--(3,.94) node[above] {$J$};
  \draw[->] (3,0)--(27,0);
  \draw[densely dashed,gray!80] (3,.837758)--(26,.837758);
  \node[anchor=south east] at (26,.837758) {$4\pi/15$};
  \foreach \x in {6,12,20,24}{\node[anchor=north] at (\x,-.018) {\x};}
  \foreach \x/\v in {6/.363646,12/.694354}{\fill[jTeal] (\x,\v) circle (2pt);}
  \draw[jBlue] (24,.80892)--(24,.82830);
  \draw[jBlue] (23.6,.80892)--(24.4,.80892) (23.6,.82830)--(24.4,.82830);
  \draw[jBlue,fill=white] (24,.81861) circle (2pt);
  \fill[jAmber] (20,.818249) ++(-.33,-.016) rectangle ++(.66,.032);
  \node[anchor=north] at (15,-.12) {Physical sites};
  \fill[jTeal] (5,.25) circle (2pt);
  \node[anchor=west] at (6,.25) {Deterministic hexagons};
  \draw[jBlue,fill=white] (5,.17) circle (2pt);
  \node[anchor=west] at (6,.17) {Sampled hexagon};
  \fill[jAmber] (5,.09) ++(-.33,-.016) rectangle ++(.66,.032);
  \node[anchor=west] at (6,.09) {Deterministic transverse disk};
 \end{scope}

 \begin{scope}[shift={(7.35cm,0)},x=.042cm,y=61cm]
  \node[anchor=west,font=\footnotesize\bfseries] at (58,.073) {(b) State refinement ($6\times6$, 20-site disk)};
  \foreach \v/\t in {0/.78,.02/.80,.04/.82,.06/.84}{
   \draw[gray!20] (54,\v)--(179,\v);
   \node[anchor=east] at (51,\v) {\t};
  }
  \draw[->] (54,0)--(54,.064) node[above] {$J$};
  \draw[->] (54,0)--(184,0);
  \draw[densely dashed,gray!80] (54,.057758)--(179,.057758);
  \node[anchor=south east] at (179,.057758) {$4\pi/15$};
  \draw[jBlue] (64,.013458)--(96,.029785)--(168,.037302);
  \draw[jAmber,dashed] (96,.007836)--(168,.030662);
  \foreach \x/\v/\e in {64/.013458/.001144,96/.029785/.000731,168/.037302/.000680}{
   \draw[jBlue] (\x,{\v-\e})--(\x,{\v+\e});
   \draw[jBlue] (\x-2,{\v-\e})--(\x+2,{\v-\e}) (\x-2,{\v+\e})--(\x+2,{\v+\e});
   \fill[jBlue] (\x,\v) circle (1.8pt);
  }
  \foreach \x/\v/\e in {96/.007836/.000867,168/.030662/.001032}{
   \draw[jAmber] (\x,{\v-\e})--(\x,{\v+\e});
   \draw[jAmber] (\x-2,{\v-\e})--(\x+2,{\v-\e}) (\x-2,{\v+\e})--(\x+2,{\v+\e});
   \draw[jAmber,fill=white] (\x,\v) circle (1.8pt);
  }
  \foreach \x in {64,96,168}{\node[anchor=north] at (\x,-.001) {\x};}
  \node[anchor=north] at (116,-.008) {Bond dimension $\chi$};
  \node[anchor=west,jBlue] at (59,.049) {Positive branch};
  \node[anchor=west,jAmber] at (59,.043) {Negative branch};
 \end{scope}
\end{tikzpicture}
\caption{Physical bulk modular commutator for Eq.~\eqref{eq:uneq-params}. (a) Width-five cylinder measurements on balanced hexagons (6, 12, 24 sites) and the 20-site transverse disk; the 24-site error bar reflects sampling uncertainty at fixed contracted marginals. (b) Fully periodic $6\times6$ torus closures at fixed 20-site disk versus cylinder bond dimension $\chi$ (four-group jackknife errors; estimated logarithm biases are $-0.0018$ to $-0.0015$).}
\label{fig:results-j}
\end{figure*}

\paragraph{Sensitivity to variational accuracy and RBM controls.}
On $3\times3$ (8-site quadrant), ED gives $J=0.626771$ and an energy-refined RBM with squared fidelity $0.998317$ gives $0.620919$. On $4\times4$ (18-site split disk), ED gives $0.789628$, whereas standalone RBMs with squared fidelities $0.59$--$0.77$ yield only $0.454$--$0.633$, highlighting that $J$ is far more sensitive to wavefunction accuracy than energy alone. On $6\times6$ (20-site disk), increasing the cylinder bond dimension $\chi=64\to96\to168$ steadily raises $J$ from $0.793458$ to $0.809785$ and $0.817302$ on the positive branch, and from $0.787836$ to $0.810662$ on the negative branch [Fig.~\ref{fig:results-j}(b)]. In a paired 24-site comparison on $6\times5$, compressing and RBM-dressing the closure shifts $J$ by $-0.00938\pm0.00114$, whereas directly optimizing end-column RBM factors on the uncompressed state lowers energy by only $9.14\times10^{-6}$ and shifts the 20-site $J$ by $(-2.4\pm2.6)\times10^{-6}$. Thus RBM dressing serves here as a variational control rather than an independent source of chirality.

\paragraph{Region size and finite-volume behavior.}
On the positive width-five cylinder, deterministic contractions of balanced hexagons with $6$ and $12$ physical sites yield $J=0.363646$ and $0.694354$, rising to $0.81861\pm0.00969$ on the 24-site hexagon at $\chi=128$ [Fig.~\ref{fig:results-j}(a)]. Crucially, a fully deterministic contraction of the 20-site transverse disk on the negative width-five cylinder ($\chi=96$) gives
\begin{equation}
 J=0.818249014284,
\end{equation}
matching the independent sampled estimate $0.817907\pm0.000292$ (estimated logarithm bias $-0.000481$) and proving that $J\simeq0.82$ is not a Monte Carlo artifact.

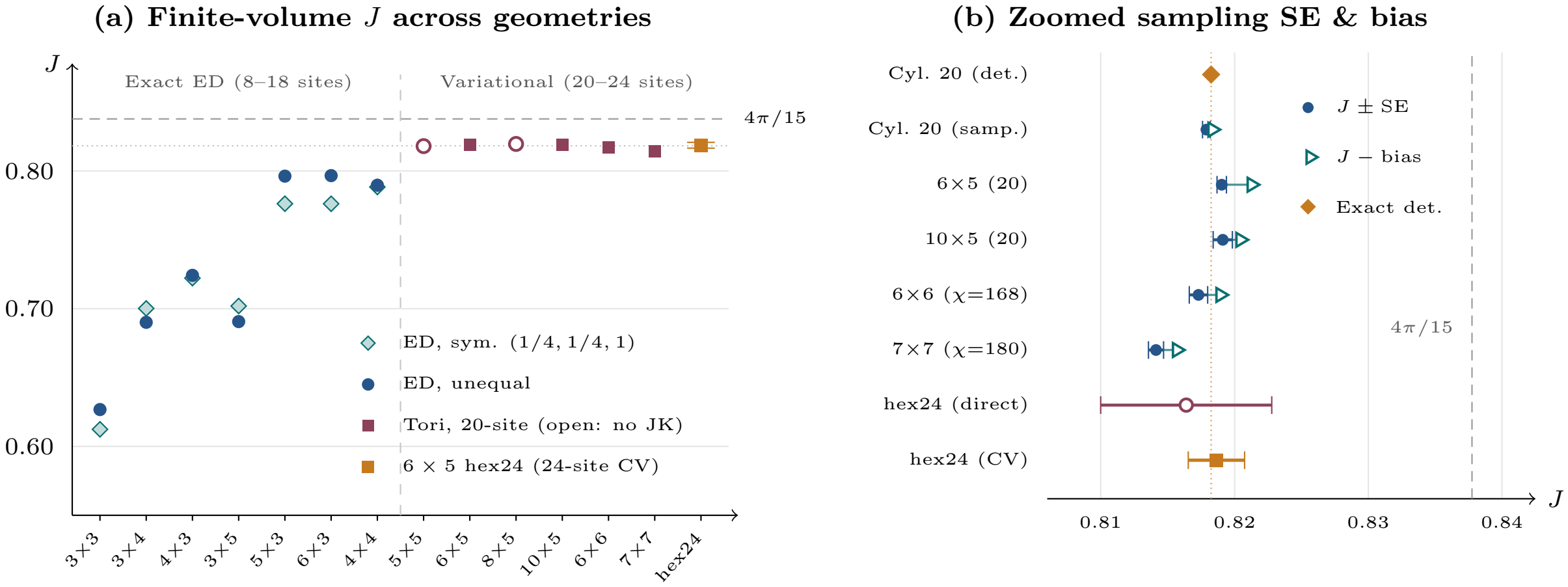
\begin{figure*}[t]
\centering
\definecolor{jTeal}{HTML}{086F70}
\definecolor{jBlue}{HTML}{26558A}
\definecolor{jPlum}{HTML}{8C405B}
\definecolor{jAmber}{HTML}{C67A1F}
\begin{tikzpicture}[every node/.style={font=\scriptsize}]
 \begin{scope}[x=0.47cm,y=14.0cm]
  \node[anchor=west,font=\footnotesize\bfseries] at (0.6,0.360) {(a) Finite-volume $J$ across geometries};
  \foreach \v/\t in {0.05/0.60,0.15/0.70,0.25/0.80}{
   \draw[gray!20] (0.4,\v)--(14.6,\v);
   \node[anchor=east] at (0.25,\v) {\t};
  }
  \draw[->] (0.4,0)--(14.8,0);
  \draw[->] (0.4,0)--(0.4,0.328) node[left] {$J$};
  \draw[densely dashed,gray!80] (0.4,0.287758)--(14.6,0.287758);
  \node[anchor=west,font=\tiny] at (14.68,0.287758) {$4\pi/15$};
  \draw[gray!50,densely dotted] (0.4,0.268249)--(14.6,0.268249);
  \draw[gray!45,dashed] (7.5,0)--(7.5,0.320);
  \node[font=\tiny,gray!65!black] at (4.0,0.314) {Exact ED (8--18 sites)};
  \node[font=\tiny,gray!65!black] at (11.1,0.314) {Variational (20--24 sites)};
  \foreach \x/\lab in {1/{$3{\times}3$},2/{$3{\times}4$},3/{$4{\times}3$},4/{$3{\times}5$},
                       5/{$5{\times}3$},6/{$6{\times}3$},7/{$4{\times}4$},8/{$5{\times}5$},
                       9/{$6{\times}5$},10/{$8{\times}5$},11/{$10{\times}5$},12/{$6{\times}6$},
                       13/{$7{\times}7$},14/{hex24}}{
   \draw (\x,0)--(\x,-0.004);
   \node[anchor=east,font=\tiny,rotate=48] at (\x+0.10,-0.008) {\lab};
  }
  \foreach \x/\v in {1/0.062406,2/0.150176,3/0.172175,4/0.151935,5/0.226202,6/0.226156,7/0.238344}{
   \draw[jTeal,fill=jTeal!25] (\x,\v) ++(0,2.2pt)--++(2.2pt,-2.2pt)--++(-2.2pt,-2.2pt)--++(-2.2pt,2.2pt)--cycle;
  }
  \foreach \x/\v in {1/0.076771,2/0.140084,3/0.174216,4/0.140622,5/0.246215,6/0.246604,7/0.239628}{
   \fill[jBlue] (\x,\v) circle (1.9pt);
  }
  \foreach \x/\v in {8/0.268018,10/0.269597}{
   \draw[jPlum,fill=white,line width=0.8pt] (\x,\v) circle (1.9pt);
  }
  \foreach \x/\v/\e in {9/0.269045/0.000352,11/0.269122/0.000720,12/0.267302/0.000680,13/0.264129/0.000572}{
   \draw[jPlum] (\x,{\v-\e})--(\x,{\v+\e});
   \fill[jPlum] (\x,\v) ++(-1.7pt,-1.7pt) rectangle ++(3.4pt,3.4pt);
  }
  \draw[jAmber,line width=0.8pt] (14,0.266544)--(14,0.270768);
  \draw[jAmber] (13.7,0.266544)--(14.3,0.266544) (13.7,0.270768)--(14.3,0.270768);
  \fill[jAmber] (14,0.268656) ++(-1.9pt,-1.9pt) rectangle ++(3.8pt,3.8pt);
  \draw[jTeal,fill=jTeal!25] (6.8,0.125) ++(0,2.0pt)--++(2.0pt,-2.0pt)--++(-2.0pt,-2.0pt)--++(-2.0pt,2.0pt)--cycle;
  \node[anchor=west,font=\tiny] at (7.3,0.125) {ED, sym. $(1/4,1/4,1)$};
  \fill[jBlue] (6.8,0.095) circle (1.8pt);
  \node[anchor=west,font=\tiny] at (7.3,0.095) {ED, unequal};
  \fill[jPlum] (6.8,0.065) ++(-1.6pt,-1.6pt) rectangle ++(3.2pt,3.2pt);
  \node[anchor=west,font=\tiny] at (7.3,0.065) {Tori, 20-site (open: no JK)};
  \fill[jAmber] (6.8,0.035) ++(-1.7pt,-1.7pt) rectangle ++(3.4pt,3.4pt);
  \node[anchor=west,font=\tiny] at (7.3,0.035) {$6\times5$ hex24 (24-site CV)};
 \end{scope}

 \begin{scope}[shift={(10.10cm,0)},x=136cm,y=0.56cm]
  \node[anchor=west,font=\footnotesize\bfseries] at (-0.008,9.00) {(b) Zoomed sampling SE \& bias};
  \foreach \v/\t in {0.004/0.81,0.014/0.82,0.024/0.83,0.034/0.84}{
   \draw[gray!20] (\v,0.3)--(\v,8.4);
   \node[anchor=north,font=\tiny] at (\v,0.18) {\t};
  }
  \draw[->] (0,0.3)--(0.0365,0.3) node[right,font=\scriptsize] {$J$};
  \draw[densely dashed,gray!80] (0.031758,0.3)--(0.031758,8.4);
  \node[anchor=east,font=\tiny,gray!70!black] at (0.0312,3.4) {$4\pi/15$};
  \draw[jAmber!75,densely dotted] (0.012249,0.3)--(0.012249,8.4);
  \foreach \y/\lab in {8/{Cyl.\ 20 (det.)},7/{Cyl.\ 20 (samp.)},6/{$6{\times}5$ (20)},
                       5/{$10{\times}5$ (20)},4/{$6{\times}6$ ($\chi{=}168$)},
                       3/{$7{\times}7$ ($\chi{=}180$)},2/{hex24 (direct)},1/{hex24 (CV)}}{
   \node[anchor=east,font=\tiny] at (-0.0005,\y) {\lab};
  }
  \draw[jAmber,fill=jAmber] (0.012249,8) ++(0,2.4pt)--++(2.4pt,-2.4pt)--++(-2.4pt,-2.4pt)--++(-2.4pt,2.4pt)--cycle;
  \foreach \y/\v/\e/\bc in {
    7/0.011907/0.000292/0.012388,
    6/0.013045/0.000352/0.015318,
    5/0.013122/0.000720/0.014481,
    4/0.011302/0.000680/0.012984,
    3/0.008129/0.000572/0.009731}{
   \draw[jTeal!75,line width=0.6pt] (\v,\y)--(\bc,\y);
   \draw[jBlue,line width=0.85pt] ({\v-\e},\y)--({\v+\e},\y);
   \draw[jBlue] ({\v-\e},\y-0.16)--({\v-\e},\y+0.16) ({\v+\e},\y-0.16)--({\v+\e},\y+0.16);
   \fill[jBlue] (\v,\y) circle (1.7pt);
   \draw[jTeal,fill=white,line width=0.7pt] (\bc,\y) ++(2.1pt,0)--++(-3.4pt,2.0pt)--++(0,-4.0pt)--cycle;
  }
  \draw[jPlum,line width=0.85pt] ({0.010388-0.006389},2)--({0.010388+0.006389},2);
  \draw[jPlum] ({0.010388-0.006389},1.84)--({0.010388-0.006389},2.16) ({0.010388+0.006389},1.84)--({0.010388+0.006389},2.16);
  \draw[jPlum,fill=white,line width=0.8pt] (0.010388,2) circle (1.8pt);
  \draw[jAmber,line width=0.95pt] ({0.012656-0.002112},1)--({0.012656+0.002112},1);
  \draw[jAmber] ({0.012656-0.002112},0.84)--({0.012656-0.002112},1.16) ({0.012656+0.002112},0.84)--({0.012656+0.002112},1.16);
  \fill[jAmber] (0.012656,1) ++(-1.9pt,-1.9pt) rectangle ++(3.8pt,3.8pt);
  \fill[jBlue] (0.0195,7.4) circle (1.6pt);
  \node[anchor=west,font=\tiny] at (0.0207,7.4) {$J\pm\mathrm{SE}$};
  \draw[jTeal,fill=white,line width=0.7pt] (0.0197,6.5) ++(2.0pt,0)--++(-3.2pt,1.9pt)--++(0,-3.8pt)--cycle;
  \node[anchor=west,font=\tiny] at (0.0207,6.5) {$J-\mathrm{bias}$};
  \draw[jAmber,fill=jAmber] (0.0195,5.6) ++(0,2.0pt)--++(2.0pt,-2.0pt)--++(-2.0pt,-2.0pt)--++(-2.0pt,2.0pt)--cycle;
  \node[anchor=west,font=\tiny] at (0.0207,5.6) {Exact det.};
 \end{scope}
\end{tikzpicture}
\caption{Finite-volume progression and uncertainty audit of the physical modular commutator $J$. (a) Exact-diagonalization values for symmetric (teal diamonds) and unequal (blue circles) endpoint weights across $3\times3$--$4\times4$ (8--18 sites), alongside large-torus variational evaluations on the 20-site transverse disk (plum squares; open circles on $5\times5$ and $8\times5$ denote runs reporting half-sample checks without a jackknife SE) and the 24-site $6\times5$ hexagonal shell (amber square). The dotted line marks the deterministic width-five cylinder benchmark ($0.818249$). (b) Zoomed horizontal error-bar comparison on $J\in[0.806,0.842]$ showing jackknife sampling errors ($\pm\mathrm{SE}$) and jackknife plug-in bias corrections ($J-\mathrm{bias}$, open teal triangles) for fixed variational states, together with the $3\times$ variance reduction from direct to control-variate (CV) readout on the 24-site hexagon. Unlike the deterministic gap enclosures in Fig.~\ref{fig:results-spectra}, these error bars quantify sampling uncertainty at fixed trial state rather than rigorous ground-state bounds.}
\label{fig:results-j-global}
\end{figure*}

Across width-five torus closures of lengths $L_x=5,6,8,10$, the 20-site disk gives $J=0.818018, 0.819045, 0.819597, 0.819122$ (flat within the $-0.00227$ bias scale). On the 24-site hexagon of the uncompressed $6\times5$ closure, independently contracted physical marginals and $2304$ joint draws with regional control variates give
\begin{equation}
 J_{6\times5,24}=0.818656\pm0.002112
\end{equation}
(direct estimate $0.816388\pm0.006389$), about $2.3\%$ below $4\pi/15$ (Fig.~\ref{fig:results-j-global}). On symmetric $4\times4$, the two lowest eigenstates give $0.788344$ and $0.778960$, while the two $x$-annulus MESs give $0.773780$ and $0.789242$. As an important caveat, rotating the 20-site disk on a positive $7\times7$ state gives $0.660761$ versus $0.814129$ with a large rotated-estimator bias of $-0.023670$; because the cylinder MPS breaks $x\leftrightarrow y$ symmetry and has larger circumferential truncation error at width seven (discarded weight $\sim10^{-3}$ at $\chi=180$ with nonzero ring-energy spread), this reflects both variational/estimator anisotropy and unresolved finite-region effects. We therefore interpret $J\simeq0.82$ as finite-volume evidence consistent with $c_-=4/5$.

\subsection{Neutral-sector overlaps and relative twist phases}
\label{subsec:results-fib}

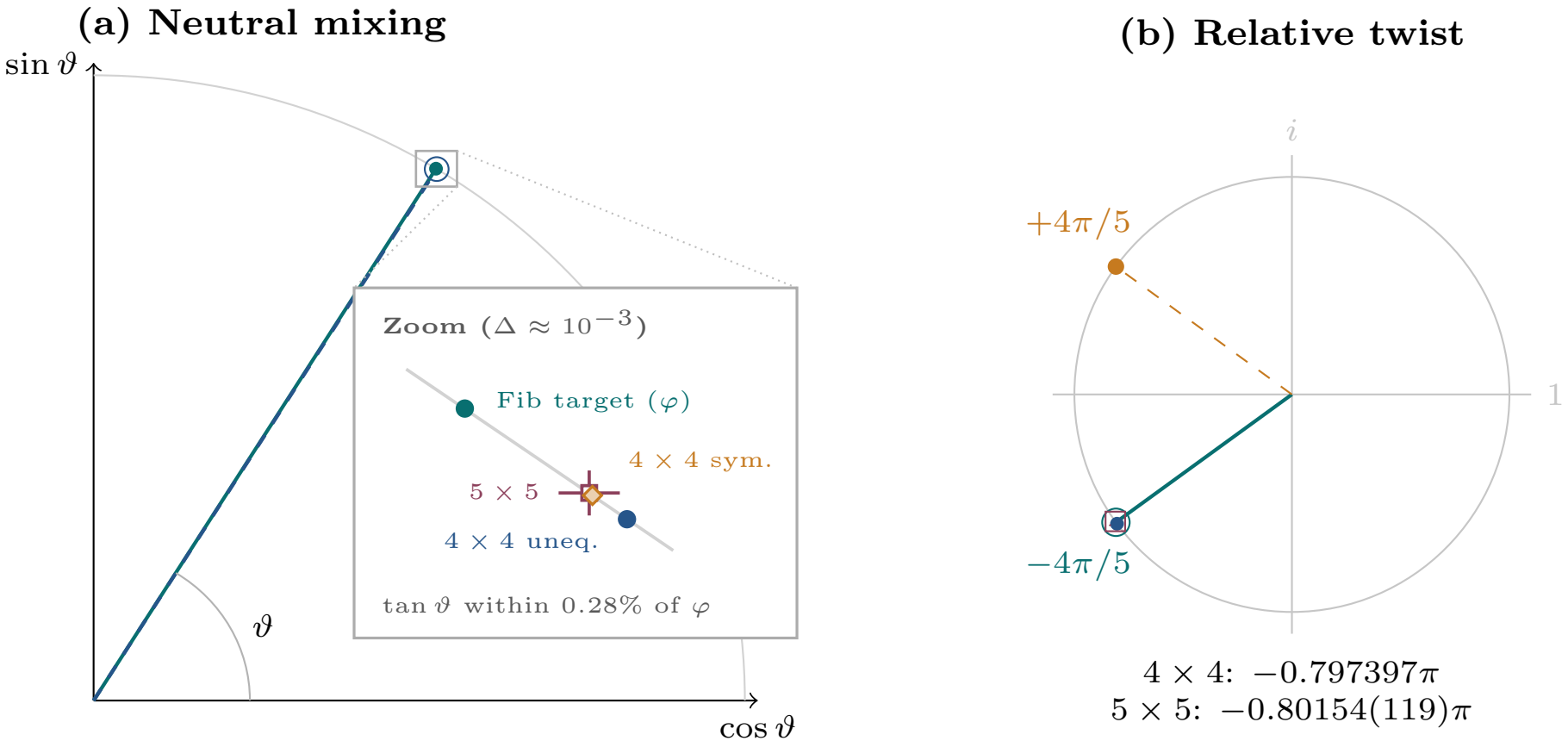
\begin{figure*}[t]
\centering
\definecolor{fibTeal}{HTML}{086F70}
\definecolor{fibBlue}{HTML}{26558A}
\definecolor{fibPlum}{HTML}{8C405B}
\definecolor{fibAmber}{HTML}{C67A1F}
\begin{tikzpicture}[every node/.style={font=\scriptsize}]
 \begin{scope}[x=5.0cm,y=4.8cm]
  \node[anchor=west,font=\footnotesize\bfseries] at (-.05,1.08) {(a) Neutral mixing};
  \draw[->] (0,0)--(1.02,0) node[below] {$\cos\vartheta$};
  \draw[->] (0,0)--(0,1.02) node[left] {$\sin\vartheta$};
  \draw[gray!35] (1,0) arc (0:90:1);
  \draw[fibTeal,thick] (0,0)--(.525731,.850651);
  \draw[fibBlue,dashed,thick] (0,0)--(.526806,.849985);
  \draw[gray!60] (.24,0) arc (0:58.2:.24);
  \node at (.26,.12) {$\vartheta$};
  \fill[fibTeal] (.525731,.850651) circle (1.5pt);
  \draw[fibBlue] (.526806,.849985) circle (2.6pt);
  \draw[gray!65,line width=0.5pt] (.495,.822) rectangle (.558,.879);
  \draw[gray!50,densely dotted] (.558,.822)--(.40,.66) (.558,.879)--(1.08,.66);
  \fill[white] (.40,.10) rectangle (1.08,.66);
  \draw[gray!65,line width=0.6pt] (.40,.10) rectangle (1.08,.66);
  \node[anchor=north west,font=\tiny\bfseries,gray!70!black] at (.42,.65) {Zoom ($\Delta\approx10^{-3}$)};
  \draw[gray!35,line width=0.7pt] (.48,.530)--(.89,.240);
  \fill[fibTeal] (.570,.467) circle (2.0pt);
  \node[anchor=west,font=\tiny,fibTeal] at (.595,.478) {Fib target ($\varphi$)};
  \draw[fibPlum,line width=0.7pt] (.714,.332)--(.808,.332) (.761,.296)--(.761,.368);
  \draw[fibPlum,fill=white,line width=0.7pt] (.761,.332) ++(-1.6pt,-1.6pt) rectangle ++(3.2pt,3.2pt);
  \node[anchor=east,font=\tiny,fibPlum] at (.708,.332) {$5\times5$};
  \draw[fibAmber,fill=fibAmber!35,line width=0.6pt] (.766,.328) ++(0,2.0pt)--++(2.0pt,-2.0pt)--++(-2.0pt,-2.0pt)--++(-2.0pt,2.0pt)--cycle;
  \node[anchor=west,font=\tiny,fibAmber] at (.798,.382) {$4\times4$ sym.};
  \fill[fibBlue] (.819,.290) circle (2.0pt);
  \node[anchor=east,font=\tiny,fibBlue] at (.800,.252) {$4\times4$ uneq.};
  \node[anchor=south west,font=\tiny,gray!70!black] at (.42,.11) {$\tan\vartheta$ within $0.28\%$ of $\varphi$};
 \end{scope}

 \begin{scope}[shift={(9.2cm,2.35cm)},x=1.67cm,y=1.67cm]
  \node[font=\footnotesize\bfseries] at (0,1.65) {(b) Relative twist};
  \draw[gray!45] (0,0) circle (1);
  \draw[gray!45] (-1.1,0)--(1.1,0) node[right] {$1$};
  \draw[gray!45] (0,-1.1)--(0,1.1) node[above] {$i$};
  \draw[fibTeal,thick] (0,0)--(-144:1);
  \draw[fibTeal] (-144:1) circle (3pt);
  \draw[fibAmber,dashed] (0,0)--(144:1);
  \fill[fibAmber] (144:1) circle (1.8pt);
  \fill[fibBlue] (-143.53146:1) circle (1.5pt);
  \draw[fibPlum] (-144.2772:1) ++(-.045,-.045) rectangle ++(.09,.09);
  \draw[fibPlum] (-144.4914:1.03) arc (-144.4914:-144.063:1.03);
  \node[anchor=south east,fibAmber] at (-.67,.64) {$+4\pi/5$};
  \node[anchor=north east,fibTeal] at (-.67,-.64) {$-4\pi/5$};
  \node[align=center] at (0,-1.38) {$4\times4$: $-0.797397\pi$\\$5\times5$: $-0.80154(119)\pi$};
 \end{scope}
\end{tikzpicture}
\caption{Neutral winding diagnostics. (a) Absolute perpendicular-cut overlap row $(\cos\vartheta,\sin\vartheta)$ on $4\times4$ (blue dashed) and Fibonacci prediction (teal), with zoomed inset resolving the Fibonacci target, $4\times4$ symmetric weights (amber diamond), $4\times4$ unequal weights (blue dot), and $5\times5$ variational pair with sampling error bars (plum square). (b) Three-cut relative neutral phases on $4\times4$ and $5\times5$ compared with the inverse Fibonacci twist $-4\pi/5$ and its conjugate $+4\pi/5$.}
\label{fig:results-fib}
\end{figure*}

Applying the winding-cut MES analysis of Sec.~\ref{subsec:winding-cuts} to the isolated six-state space on $4\times4$ separates the exact $\mathbb Z_3$ charge factor (Fourier magnitudes $1/\sqrt3$, three-cut Bargmann invariant $-i/(3\sqrt3)$) from the dynamical neutral doublet. For Eq.~\eqref{eq:uneq-params}, the perpendicular-cut neutral overlap magnitudes are $0.526806$ and $0.849985$, giving
\begin{equation}
 \tan\vartheta=1.613468,
 \qquad
 \varphi=\frac{1+\sqrt5}{2}=1.618034\ldots,
\end{equation}
within $0.28\%$ of the Fibonacci prediction [Fig.~\ref{fig:results-fib}(a)]. The symmetric couplings of Eq.~\eqref{eq:sym-params} perform slightly better still ($0.526577, 0.850128$; maximum entrywise discrepancy $0.000846$ from $|S_{\mathrm{Fib}}|$, vs.\ $0.001075$ for unequal weights), and the $5\times5$ variational pair yields $0.526556(204)$ and $0.850141(126)$.

Including the diagonal $d=x-y$ cut gives a neutral relative phase of $-0.797397\pi$ on $4\times4$ and $-0.80154(119)\pi$ on $5\times5$, closely matching the inverse Fibonacci twist $-4\pi/5$ and sharply excluding $+4\pi/5$ [Fig.~\ref{fig:results-fib}(b)]. In the full six-state $4\times4$ comparison, the predicted inverse spin phases yield squared overlap $0.999986$, dropping to $0.719556$ when the neutral phases are reversed. Thus the positive bulk $J$, negative imaginary charge Bargmann invariant, and negative neutral relative phase are mutually consistent with $\mathrm{Fib}\boxtimes\overline{\mathrm{SU}(3)_1}$ and $c_-=4/5$. The total topological entanglement entropy~\cite{KitaevPreskill2006,LevinWen2006} (target $\gamma=\log\sqrt{3(1+\varphi^2)}\simeq1.19227$) has not yet been evaluated at Eq.~\eqref{eq:uneq-params}, though an earlier two-endpoint benchmark ($g=0.60$) gave annular entropy difference $0.9800$ versus $2\log\varphi\simeq0.9624$.

\section{Conclusions and outlook}
\label{sec:conclusions}

We have constructed a local, flux-conserving qutrit Hamiltonian on a honeycomb torus by coupling critical three-state Potts chains through a four-endpoint interchain filter that suppresses the competing $\Delta=7/15$ staggered parafermion sector. Unlike classical defect ensembles, this microscopic Hamiltonian gives direct access to complex wavefunction phases, bulk modular commutators, and rigorous finite-volume excitation spectra in the physical spin basis. We also demonstrated why our phased brick-wall bond algebra is algebraically and spectrally distinct from the generalized Kitaev construction of Ref.~\cite{bjtq}, and verified that the chiral response and neutral gap are robust between symmetric ($b_L=b_R=1/4,\zeta=1$) and unequal endpoint weights.

Taken together, the deterministic six-state gap certificates on $4\times4$ ($\Delta_{\mathrm{phys}}\simeq2.1724$), $6\times4$, $4\times6$, and $4\times8$ at $U=10$, the volume-independent flux-defect lower bound ($\ge2.789$ per defect), the physical bulk modular commutator ($J\simeq0.82$ vs.\ $4\pi/15$), and the three-cut MES overlaps ($\tan\vartheta=1.6135$ vs.\ $\varphi$, relative phase $-0.7974\pi$ vs.\ $-4\pi/5$) provide consistent finite-volume evidence for $\mathrm{Fib}\boxtimes\overline{\mathrm{SU}(3)_1}$ chiral Potts topological order.

The central open question is whether $\delta_{01}\to0$ while $\Delta_{\mathrm{phys}}$ remains open as both torus periods diverge. Future work should map the phase diagram in $(g,\zeta,U)$---especially spontaneous flat-flux stability at $U=0$ on larger lattices---and perform independent infinite-cylinder tests including chiral $W_3$ edge entanglement spectra, total topological entanglement entropy, and physical momentum polarization~\cite{TuZhangQi2013,CincioVidal2013}. All deterministic finite-torus gap certificates, exact-diagonalization records, and verification scripts are archived in the project repository for independent replay and can be accessed upon request.

\begin{acknowledgments}
The authors are grateful to Bowen Shi for useful discussions. W.~C.\ is supported by the National Natural Science Foundation of China (Grant No.~42530108). AI-assisted tools were used for coding and manuscript preparation; the authors directed all calculations, independently reviewed all derivations, certificates, and numerical results, and take full responsibility for the manuscript.
\end{acknowledgments}

\appendix

\section{Chiral three-state Potts modular data}
\label{app:modular-data}

The proposed chiral edge of the 2D phase is the $\mathbb Z_3$ parafermion coset $\widehat{\mathfrak{su}}(2)_3/\widehat{\mathfrak u}(1)$ ($c=4/5$), whose local bosonic chiral algebra is the $W_3$ minimal-model algebra~\cite{zf,cardycft}. Its six irreducible modules---which also label the six bulk anyons---are listed in Table~\ref{tab:primaries} in coset notation $(\ell,m)$ with $0\le\ell\le3$, $m\in\mathbb Z_6$, $\ell+m\equiv0\pmod2$, and $(\ell,m)\sim(3-\ell,m+3)$. Writing $(r,x)=\psi^r\times x$ with $r\in\mathbb Z_3$ and $x\in\{\mathbf 1,\varepsilon\}$, the fusion rules factorize into $\mathbb Z_3$ charge addition ($\psi^3=\mathbf 1$) and Fibonacci fusion ($\varepsilon\times\varepsilon=\mathbf 1\oplus\varepsilon$, $d_\varepsilon=\varphi$).

\begin{table}[tbp]
\centering
\caption{The six primary sectors of the chiral $\mathbb Z_3$ parafermion CFT and bulk anyons of $\mathrm{Fib}\boxtimes\overline{\mathrm{SU}(3)_1}$, with conformal weights $h_a$, topological spins $\theta_a=e^{2\pi i h_a}$, and quantum dimensions $d_a$ ($\varphi=(1+\sqrt5)/2$).}
\label{tab:primaries}
\begin{ruledtabular}
\begin{tabular}{llcccc}
$a$ & Sector & $(\ell,m)$ & $h_a$ & $\theta_a$ & $d_a$ \\
\hline
$\mathbf 1$      & Identity & $(0,0)$  & $0$    & $1$             & $1$ \\
$\psi$           & Parafermion & $(0,2)$  & $2/3$  & $e^{4\pi i/3}$  & $1$ \\
$\psi^\dagger$   & Conj.\ parafermion & $(0,-2)$ & $2/3$  & $e^{4\pi i/3}$  & $1$ \\
$\varepsilon$    & Energy & $(2,0)$  & $2/5$  & $e^{4\pi i/5}$  & $\varphi$ \\
$\sigma$         & Spin & $(2,2)$  & $1/15$ & $e^{2\pi i/15}$ & $\varphi$ \\
$\sigma^\dagger$ & Conj.\ spin & $(2,-2)$ & $1/15$ & $e^{2\pi i/15}$ & $\varphi$ \\
\end{tabular}
\end{ruledtabular}
\end{table}

As a modular tensor category, the bulk order is $\mathrm{Fib}\boxtimes\overline{\mathrm{SU}(3)_1}$ with total quantum dimension $\mathcal D=\sqrt{3(1+\varphi^2)}$, twist matrix $\Theta=\operatorname{diag}(\theta_a)$, $T=e^{-2\pi i c/24}\Theta$, and factorized modular $S$ matrix~\cite{teo}
\begin{equation}
 S=\frac{1}{\sqrt{1+\varphi^2}}
 \begin{pmatrix}U & \varphi U \\ \varphi U & -U\end{pmatrix},\quad
 U=\frac{1}{\sqrt3}
 \begin{pmatrix}1&1&1\\1&\omega^2&\omega\\1&\omega&\omega^2\end{pmatrix},
 \label{eq:modular-S}
\end{equation}
satisfying $S^2=(ST)^3=C$. On a torus flux basis $|b\rangle$, Wilson loops act by $\mathcal W_x(a)|b\rangle=(S_{ab}/S_{\mathbf 1 b})|b\rangle$ and $\mathcal W_y(a)|b\rangle=\sum_c N_{ab}^{\ \ c}|c\rangle$, directly linking perpendicular winding-cut MES overlaps to Eq.~\eqref{eq:modular-S}~\cite{mes} and three-cut phases to $\theta_\varepsilon^{-1}=e^{-4\pi i/5}$.

In the nonchiral diagonal Potts CFT ($Z=\sum_a|\chi_a|^2$), the six $W_3$-preserving Verlinde defect lines $\{\eta^r,\eta^r W\}$ (with $\eta^3=\mathbf 1$, $W^2=\mathbf 1\oplus W$) and Kramers--Wannier duality line $N$ ($N^2=\mathbf 1\oplus\eta\oplus\eta^2$) generate twisted Hilbert spaces $\mathcal H_m^{(Q)}$~\cite{twisted,anyonchains,pottsdefects}. $\mathbb Z_3$ parafermionization~\cite{yaofurusaki,shaoTASI} reorganizes these charge-graded twisted sectors via $Z_{\mathcal P_\pm}[a,b]=\frac13\sum_{m,n}\omega^{\pm(m-a)(n-b)}Z_{m,n}$, producing in the vacuum sector both the chiral parafermions $\psi_R$ $(2/3,0)$ / $\psi_L$ $(0,2/3)$ and the mixed-chirality primaries $\Phi_R\sim\sigma\bar\varepsilon$ $(1/15,2/5)$ and $\Phi_L\sim\varepsilon\bar\sigma$ $(2/5,1/15)$ with identical spin modulo integers ($s_\Phi\equiv s_\psi\pmod 1$) but smaller scaling dimension $\Delta_\Phi=7/15<\Delta_\psi=2/3$, which is the CFT origin of the staggered lattice contaminant in Eq.~\eqref{eq:continuum-exp}.

\section{Measurement geometries, large-disk \texorpdfstring{$J$}{J} algorithm, and spectral bounds}
\label{app:methods}

\subsection{Physical disk masks and winding annuli}

Write $(i,y)$ for the unit cell containing the two physical qutrits $o_{i,y}$ ($s=0$) and $e_{i,y}$ ($s=1$) at lifted brick-wall coordinates $(2i+y+s,y)$. Every disk partition $(A,B,C)$ below is contractible, has nonempty exterior $D$, and is oriented counterclockwise around its interior junction hexagon:
\begin{itemize}
 \item \emph{8-site quadrant} ($3\times3$ and common control): $A=\{(0,0)\}$, $B=\{(1,0)\}$, $C=\{(0,1),(1,1)\}$ (both qutrits per cell).
 \item \emph{12-site rectangles}: $3\times2$ ($4\times3$) has $A=\{(0,0),(0,1)\}$, $B=\{(1,0),(2,0)\}$, $C=\{(1,1),(2,1)\}$; $2\times3$ ($3\times4,3\times5$) has $A=\{(0,0),(0,1)\}$, $B=\{(1,0),(1,1)\}$, $C=\{(0,2),(1,2)\}$.
 \item \emph{16-site $4\times2$ strip} ($5\times3,6\times3$): $A=\{(0,0),(1,0)\}$, $B=\{(2,0),(3,0)\}$, $C=\{(0,1),(1,1),(2,1),(3,1)\}$.
 \item \emph{18-site split $3\times3$ disk} [$4\times4$, Fig.~\ref{fig:bulk-junction}(a)]: starts from $A_0=\{(0,0),(1,0),(0,1)\}$, $B_0=\{(2,0),(2,1),(1,1)\}$, $C=\{(0,2),(1,2),(2,2)\}$, moving $o_{1,1}$ from $B_0$ to $A_0$ ($|A|=7,|B|=5,|C|=6$).
 \item \emph{20-site transverse disk} [$5\times5$--$7\times7$ and cylinders, Fig.~\ref{fig:bulk-junction}(b)]: $A=\{(1,0),(0,1),(1,1)\}$, $B=\{(2,0),(2,1),(3,1)\}$, $C=\{(0,2),(1,2),(2,2),(3,2)\}$.
 \item \emph{Balanced hexagonal shells} [6, 12, 24 sites, Fig.~\ref{fig:bulk-junction}(c)]: vertices within graph distance $0,1,2$ of a central hexagon, split into three $120^\circ$ counterclockwise wedges of $2,4,8$ qutrits.
\end{itemize}
The origin-zero winding annuli on even-by-even tori are the row $\{(i,0)\}$ along $x$ (supporting $W_x$ built from alternating $W(1,1)^{\pm(-1)^i}$), the column $\{(0,y)\}$ along $y$ ($W_y$ from alternating $Z^{\pm(-1)^y}$), and the diagonal strip $\{o_{i,-i},e_{i,-i-1}\}$ along $d=x-y$ ($W_d$ from $X$ on each site), obeying Eq.~\eqref{eq:three-loop}.

\subsection{Evaluating the physical modular commutator on large disks}
\label{app:large-disk-j}

Directly forming $\rho_{ABC}$ on $20$- or $24$-qutrit disks ($3^{24}\approx2.8\times10^{11}$ states) is impossible by ordinary partial trace, and flat-sector coordinates $q\in\mathbb Z_3^{M+\delta}$ are nonlocal in physical qutrits. We therefore combine exact flux-orbit compression with three strategies matched to geometry and disk size.

\paragraph{Flux-compressed regional block reduction.}
For any physical subregion $R$, let $\mathcal A_R$ be the algebra of clock words on $R$ commuting with every hexagonal flux $F_{i,y}$. Symplectic reduction of $\mathcal A_R$ over $\mathbb F_3$ yields $q_R$ canonical Weyl pairs $(X,Z)$ and $h_R$ commuting central stabilizers; for a disk $(A,B,C)$, we select one ambient Lagrangian inside $\mathcal A_{ABC}$ that simultaneously polarizes $\mathcal A_{AB}$ and $\mathcal A_{BC}$. Global flat-sector coordinates then split into fixed exterior \emph{backgrounds} (spectators) $s$, which no word in $\mathcal A_R$ can alter, and finite flux-preserving regional \emph{shift orbits} $x\in\mathcal O_R(s)$. Because distinct backgrounds have zero cross terms for all observables on $R$,
\begin{equation}
 \rho_R=\sum_s |\phi_s\rangle\langle\phi_s|,
 \label{eq:bg-sum}
\end{equation}
where $|\phi_s\rangle$ collects $\Psi(s,x)$ over $x\in\mathcal O_R(s)$. A phased ternary FFT over the commuting regional stabilizers maps each orbit vector into a compact purification panel of shape $(\text{hidden},\,3^{h_R},\,3^{q_R})$, splitting $\rho_R$ into $3^{h_R}$ independent blocks of size $3^{q_R}\ll 3^{|R|}$ while keeping the exact physical eigenvalue multiplicity $m_R=3^{|R|-n_{\mathrm{flux}}(R)+q_R}$ entering $K_R=-\log\rho_R$.

\paragraph{Deterministic cylinder contraction and reweighted Born-MPS sampling ($20$-site disks).}
On long cylinders, contracting the 1D MPS from left and right up to the disk sums over all exterior backgrounds $s$ analytically, yielding tiled, charge-blocked crossing Gram tables for every flat Weyl moment. All $AB$ and $BC$ moments are transformed by ternary FFT into exact physical blocks $\rho_{AB},\rho_{BC}$ and diagonalized to form $K_{AB},K_{BC}$. Joint contributions are then streamed one shift-basis diagonal at a time via FFT of the Gram table---never storing $\rho_{ABC}$ in memory---yielding the deterministic $20$-site result $J=0.818249$.

On periodic tori ($5\times5$--$10\times5$, $6\times6$, $7\times7$) with coherent closures $|\Psi(c)\rangle=\sum_\alpha c_\alpha|\Psi_\alpha\rangle$, we sample exterior backgrounds $s$ independently from a compressed open-boundary Born MPS proposal (eliminating MCMC autocorrelation). For each anchor $s$, the full $ABC$ shift orbit $\Psi(s,x)$ is evaluated in one exact pass by factoring out fixed exterior sites and cutting the active interval to minimize left/right branching $3^{l}+3^{r}$. Reweighting each background by its exact target-to-proposal orbit mass ratio $\sum_{x}|\Psi(s,x)|^2/\sum_{x}|\Psi_{\mathrm{prop}}(s,x)|^2$ removes proposal bias, and a four-group delete-one jackknife quantifies both sampling error and finite-sample plug-in logarithm bias $(n-1)(\bar J_{\mathrm{loo}}-J)$.

\paragraph{Two-stage overlap readout without forming $\rho_{ABC}$ ($24$-site hexagon).}
On the $24$-site hexagonal shell, enumerating the joint $ABC$ orbit per background is prohibitive, whereas the individual $16$-site regions $AB$ and $BC$ remain tractable. Using $J=-2\operatorname{Im}\langle K_{AB}\Psi|K_{BC}\Psi\rangle$ [Eq.~\eqref{eq:physical-j}], $\rho_{ABC}$ is never constructed:
\begin{enumerate}
 \item \emph{Pass~1 (fit and freeze separate regional logs).} Draw an independent training batch of backgrounds $s$ from a $99\%$ compressed Born-MPS / $1\%$ uniform clock mixture (ensuring strictly positive proposal weight everywhere), stream reweighted $16$-site panels separately for $AB$ and $BC$ to accumulate their block covariances, diagonalize each charge block, and freeze the low-rank spectral representation $(U_b,k_b)$ and subtracted mean $\bar k_R=\langle K_R\rangle$.
 \item \emph{Pass~2 (independent held-out overlap evaluation).} On a fresh held-out batch of configurations $q$ drawn independently of Pass~1, apply the frozen $K_{AB}$ and $K_{BC}$ on single $16$-site $AB$- and $BC$-orbits to obtain $u(q)=(K_{AB}\Psi)(q)$ and $v(q)=(K_{BC}\Psi)(q)$, and compute
 \begin{equation}
  J=\frac{\mathbb E_Q\bigl[-2\,\mathrm{Im}\{u(q)^*v(q)\}/Q(q)\bigr]}
         {\mathbb E_Q\bigl[|\Psi(q)|^2/Q(q)\bigr]}.
 \end{equation}
\end{enumerate}
Freezing $K_{AB}$ and $K_{BC}$ before Pass~2 prevents in-sample overfitting bias and separates readout variance from marginal-log estimation uncertainty. Conditional orbit summation and cross-fitted regional control variates across nested training sizes ($1024\to2048\to4096$) reduce the $24$-site $6\times5$ error bar to $J=0.81866\pm0.00211$.

\subsection{Uniform local-twist bound for nonflat flux sectors}

Assigning elementary bond rephasing exponents $(s_t,s_d,s_v)=(1,1,-1)$ on one cell shifts $F_{i,y}$ by one unit modulo three via $s_F(i,y)=s_v(i,y)-s_v(i+1,y)-s_d(i,y)+s_d(i,y+1)-s_t(i+1,y)-s_t(i,y+1)$. For any torus with $L_x\ge4$ and $L_y\ge3$, exactly $22$ forward Hermitian bond-word pairs in $H(0)$ change phase; their union sits on $16$ physical qutrits ($4\times3$ cells) and uses $17$ linearly independent bond generators. Because no global bond relation fits inside this patch, every step in a telescoping path between the flat sector and a sector with $n_f$ nonflat faces is unitarily equivalent on the patch to the single-source difference $D$, giving $|E_f(0)-E_0(0)|\le\|D\|\,n_f$. The $22$ active terms span a ternary Weyl algebra decomposing into nine Hermitian blocks of dimension $3^7=2{,}187$. Outward-rounded interval arithmetic and verified integer Gram factorizations certify $\|D\|\le6.970509278$ (symmetric) and $\|D\|\le7.210742549$ (unequal), yielding
\begin{equation}
 E_f(U)-E_0(U)\ge(U-\|D\|)\,n_f
 \qquad(L_x\ge4,\;L_y\ge3),
\end{equation}
or at least $2.789257\,n_f$ ($3.02949\,n_f$ symmetric) at $U=10$.

\subsection{Two-layer Schur-complement count on rectangular tori}

On $6\times4$, $4\times6$, and $4\times8$, the flat-sector Hamiltonian in one charge copy decomposes as $h=A+B$, where $A$ sums disjoint conditional row rings and $B=TAT^{-1}$ is its one-row translate [Fig.~\ref{fig:tn-methods}(b)], controlled to within $8\delta$ on $4\times8$ by the certified single-ring error $\delta$. Fixing two-row translation, transverse momentum, and clock inversion leaves an involution $V=e^{-i\pi k/4}T$ with signs $\sigma=\pm1$ on which $\langle h\rangle=2\langle A\rangle$. For test threshold $E=2\theta$ and head projector $P=\mathbf 1_{A<b}$ ($b=-45.5$, $17{,}589$ complete four-ring products on $4\times8$), completing the square on $Q=I-P$ yields, for any dyadic head matrix $X$,
\begin{equation}
 \begin{aligned}
  \tfrac12\langle\psi,(h-E)\psi\rangle\ge{}
  &\langle x,[P(A-\theta)P+KX\\
  &\quad+X^\dagger K-X^\dagger MX]x\rangle,
 \end{aligned}
\end{equation}
with $x=P\psi$, $K=I-\sigma PVP$, and $M=PVQ(A-\theta)^{-1}QVP$. Bounding $(A-\theta)^{-1}$ above past an intermediate cutoff $b_m$ by convex chord majorants $G_1$ (single-ring positive parts, nonzero transverse momenta) or $G_2$ (disjoint ring-pair positive parts, zero transverse momentum) evaluates an operator upper bound on $M$ from factorized local ring projectors without ever forming a $3^{32}$-dimensional vector. Strictly one-sided rounded inertia checks over all $64$ symmetry-sign blocks certify $E_2>-91.19756037$ on $4\times8$ (at most two states below threshold, both at zero momentum and even inversion), which with $E_1\le-91.720581$ gives the deterministic interval in Table~\ref{tab:spectra}.

\bibliography{main}

\end{document}